\documentclass[pdflatex,sn-basic]{sn-jnl}

\usepackage{amsmath}
\usepackage{graphicx}%
\usepackage{multirow}%
\usepackage{amsmath,amssymb,amsfonts}%
\usepackage{amsthm}%
\usepackage{mathrsfs}%
\usepackage[title]{appendix}%
\usepackage{xcolor}%
\usepackage{textcomp}%
\usepackage{manyfoot}%
\usepackage{booktabs}%
\usepackage{algorithm}%
\usepackage{algorithmicx}%
\usepackage{algpseudocode}%
\usepackage{listings}%
\usepackage[]{natbib}
\usepackage{subfigure,url}

\usepackage{mathtools}

\usepackage{hyperref} 
\usepackage[normalem]{ulem}

\usepackage{nicematrix}

\usepackage{tikz}
\usepackage{subcaption}
\usepackage{graphicx}
\usetikzlibrary{patterns}

\theoremstyle{thmstyleone}%
\newtheorem{theorem}{Theorem}%  meant for continuous numbers
\newtheorem{proposition}[theorem]{Proposition}% 

\theoremstyle{thmstyletwo}%

\theoremstyle{thmstylethree}%

\begin{document}

\title[Persistence of Lotka-Volterra Food Chains]{Persistence of Lotka-Volterra Food Chains}

\author*[1,2]{\fnm{Sepideh} \sur{Vafaie}}\email{vafaies1@montclair.edu}

\author[3]{\fnm{Deepak} \sur{Bal}}\email{bald@montclair.edu }

\author[4]{\fnm{Michael} A.S. \sur{Thorne}}\email{mior@bas.ac.uk}
\author[2]{\fnm{Eric} \sur{Forgoston}}\email{eric.forgoston@montclair.edu}

\affil*[1]{\orgdiv{Department of Earth and Environmental Studies}, \orgname{Montclair State University}, \orgaddress{\street{1 Normal Avenue}, \city{Montclair}, \postcode{07043}, \state{NJ}, \country{USA}}}

\affil[2]{\orgdiv{School of Computing}, \orgname{Montclair State University}, \orgaddress{\street{1 Normal Avenue}, \city{Montclair}, \postcode{07043}, \state{NJ}, \country{USA}}}

\affil[3]{\orgdiv{Department of Mathematics}, \orgname{Montclair State University}, \orgaddress{\street{1 Normal Avenue}, \city{Montclair}, \postcode{07043}, \state{NJ}, \country{USA}}}

\affil[4]{\orgdiv{British Antarctic Survey, High Cross}, 
\orgaddress{\street{Madingley Road}, \city{Cambridge}, \postcode{CB3 0ET}, \country{UK}}}

\abstract{In classical analytical studies of persistence of Lotka-Volterra food chains, self-regulation often was either ignored entirely, or applied only to the basal species. This enabled a more tractable analysis but is ecologically unrealistic. To overcome this difficulty, we develop a parameter-averaged (simplified)  model in which individual death, self-regulation, and interaction rates are replaced by their averages. This leads to a tridiagonal interaction matrix having constant diagonals. Using an $\mathbf{LU}$ decomposition with the cross-ratio solution of the recursion, we derive a closed-form expression for the coexistence equilibrium of a food chain of arbitrary length. The positivity of this solution allows one to evaluate persistence as well as providing analytical approaches to asking questions such as basal requirement with increasing food chain length. For two-species chains, we analytically find probabilities that show how often the simplified and full heterogeneous (foundational) models disagree on predator persistence. This probability remains below 1\% when rates lie in a narrow interval around their averages. For rates drawn from larger intervals, the probability is at most 5.32\% for a uniform distribution, and below 8\% for a non-uniform distribution. For chains consisting of 3-100 species, simulations show that the mean absolute error (MAE) in extinct species predicted by the two models remains below one species for shorter chains ($n\leq 10$) with low-to-moderate heterogeneity. The MAE grows with rate variability and chain length, and reaches a peak at intermediate extinction levels. The simplified model provides an analytical benchmark that agrees closely with the foundational model for short-to-moderate length food chains. The results provide a novel approach  for analyzing food chains.}



\maketitle

\section{Introduction}\label{sec1}
Food webs describe the network of feeding interactions that govern energy flow and consumer-resource dynamics in ecosystems, and they provide a fundamental framework for understanding community structure \citep{elton1927, paine1980, pimm1982food, hall1993food, winemiller1996food}. %One central question has been how food web structure relates to stability: early work suggested that greater complexity promotes stability \citep{macarthur1955fluctuations}, whereas random-matrix analyses showed the opposite \citep{may2001stability}, and later studies emphasized that the organization and strength of interactions, such as omnivory and weak links, determine stability \citep{pimm1979structure, martinez1992constant, mccann1998weak, dunne2005modeling}. 
The Lotka-Volterra model \citep{lotka1920undamped, lotka1927fluctuations} is one of the most widely-used frameworks for studying the dynamics of food webs. It has been widely applied to study local stability, feasibility, and extinction of species in multi-trophic communities \citep{pimm1980,holt1997,may2001stability, grilli2017,vafaie2025exploring}. Although biomass equilibrium densities in Lotka-Volterra food webs can be computed numerically, heterogeneous food webs generally lack closed-form analytical expressions for species densities along with explicit persistence criteria. Therefore, researchers have historically considered simpler structures, such as food chains, for theoretical analysis.

For food chains with fewer numbers of species, persistence can be studied using equilibrium analysis combined with linearization techniques \citep{rescigno1972struggle,freedman1977mathematical,may2001stability}. For higher-dimensional food chains with increased analytic complexity, graph-theoretic methods may be more useful \citep{yorke1973predator}. Gard and Hallam \citep{gard1979persistence} modeled a  food chain with an arbitrary number of species. They considered food chains with a single basal prey at the bottom, and where each predator in the food chain feeds only on the species directly below it. They evaluated species persistence based solely on the system's parameters and structure using a persistence-extinction Lyapunov function. In their work, only the basal species was affected by self-regulation.
In another study involving Lotka-Volterra food chains, Massarelli et al. \citep{massarelli2014effect} derived sustainability constants to determine which species go extinct. They also showed that having an odd or even number of species determines whether the food chain is regulated by predators or by resources. However, their model does not include self-regulation at any trophic level.

In more recent studies, Hening and Nguyen investigated persistence in stochastic Lotka-Volterra food chains with no self-regulation among predators \citep{hening2018stochastic} and with self-regulation at all levels \citep{hening2018b}. They were able to find a closed-form expression for the equilibrium density of the top predator, but only for a special case where they assumed equal death, competition and predation rates. However, they did not relate these constant values to the individual rates of a heterogeneous food chain. Bena\"{i}m et al.~\citep{benaim2020stochastic} studied persistence in degenerate stochastic Lotka-Volterra food chains. They derived an explicit, but complicated, formula for the coexistence equilibrium that accounts for stochastic fluctuations. Although a useful method for studying persistence in food chains, the complexity of the formula makes it difficult to understand how the persistence of species depends on individual rates. Bourquin~\citep{bourquin2023persistence} studied persistence in a Lotka-Volterra food chain that randomly switches between different environments represented as vector fields. By averaging the vector fields, they showed that all species persist if and only if the averaged food chain has a positive equilibrium. While the latter studies \citep{hening2018b,hening2018stochastic, benaim2020stochastic,bourquin2023persistence} focus on stochastic or randomly-switched environments, explicit analytical persistence criteria remain unresolved
for deterministic heterogeneous food chains
with self-regulation at all trophic levels.

As noted above, a key contribution to this line of work was made by Gard and Hallam \citep{gard1979persistence}. But their analysis only considered self-regulation for the basal species. However, in real communities, consumers at all trophic levels can limit their own growth through intraspecific competition. Including self-regulation for all species makes the model more realistic, but then the persistence criteria are much more difficult to derive analytically. In this article, we extend the model of Gard and Hallam to include self-regulation for every species in the food chain. To overcome the resulting analytical difficulty, we develop a novel, simplified model in which the individual rates are replaced by their averages. Although actual food chains exhibit trophic and allometric gradients, our parameter-averaged approximation serves as a tractable, analytic benchmark.
The simplified model is built on our previous work \citep{vafaie2025exploring}, in which we showed that the extinction process in complex Lotka-Volterra cascade models can be predicted using only the sums of the birth, death, and interaction rates across all species, rather than each individual rate. Here, we replace individual rates with their averages rather than sums to preserve per-species scaling across food chains of arbitrary length. 

Specifically, all self-regulation rates on the diagonal are replaced with their average value, and all subdiagonal and superdiagonal interaction rates are replaced with the average of their respective groups. All other off-diagonal elements are equal to zero. Since the system has only one basal species, the birth rate is simply the basal birth rate. All death rates are replaced with their average value. This approach significantly reduces the number of parameters. The result is a simpler, analytically solvable system that captures the core dynamics of a heterogeneous food chain. Using $\mathbf{LU}$ decomposition and a cross-ratio method for the resulting recurrence, we derive a closed-form analytical solution for the equilibrium densities of a food chain of arbitrary length. Because positive interior equilibria in self-regulated Lotka-Volterra food chains are globally asymptotically stable \citep{harrison1979}, positivity of our closed-form expressions provides explicit persistence criteria. For the two-species case, we also derive exact analytical probabilities that the simplified and original (foundational) models disagree on persistence. We compare the performance of our simplified model with the foundational model, where all individual rates are preserved, and show that the simplified model provides an accurate benchmark for short-to-moderate length food chains with low-to-moderate rate variability. The comparison also demonstrates how the error grows
with heterogeneity in the individual rates and chain length.

The rest of the article is organized as follows. In Section~\ref{sec2}, we introduce the foundational and simplified models and derive a closed-form analytical solution for the equilibrium densities. We also derive persistence criterion in terms of the ratio of the basal birth
rate to the mean predator death rate. In Section~\ref{sec:twoSpcs_Chain}, we derive the exact analytical probabilities of inconsistency between the simplified and foundational models for a two-species food chain. In Section~\ref{sec:Log_Chain}, we numerically evaluate the inconsistency between the two models for longer food chains with three or more species. Finally, Section~\ref{sec:dis,Con} presents the discussion and conclusions.

\section{Lotka–Volterra Food Chain Models}\label{sec2}
\subsection{Foundational Food Chain Model}\label{sec:FCModel}
A food chain, with population densities given by $X_i$, for $i=1,\ldots, n$, can be depicted for $n$ species as 
\begin{equation*}
X_n \longrightarrow X_{n-1} \longrightarrow \cdots \longrightarrow X_2 \longrightarrow X_1.
\label{equ:Chain_structure}
\end{equation*}
This is a simplified form of a food web, consisting of a single basal species, $X_1$, several intermediate predator/prey species, $X_2$ to $X_{n-1}$, and a single top predator, $X_n$, with each species occupying a distinct trophic level. The arrow indicates the direction from predator to prey. 

Crucially, to ensure persistence of the entire food chain, there must be enough basal species biomass available for consumption by species at higher trophic levels. If there is not enough basal biomass, then a non-basal species, and all other species above it in the food chain,
will go extinct. In a similar vein, if the death rate of a non-basal
species is too high to be offset by gains from prey consumption, the non-basal species, and all other species above it, will go extinct.

The dynamics of food webs and food chains are generally described using the Lotka–Volterra system of equations, given as

\begin{equation}
    \frac{dX_i}{dt} = X_i\Bigg(b_i + \sum_{j} a_{ij}X_j\Bigg),
\quad    i=1,...,n, \label{equ:L-V}
\end{equation}
where \(X_i\) denotes the population density of species \(i\), \(b_i\) is the intrinsic growth rate/death rate of the basal species/non-basal species, and $n$ is the total number of species in the food web/food chain.  The elements, $a_{ij}$, are the predator-prey interaction rates. Above the diagonal, where $i<j$, then $a_{ij}<0$ as these rates are related to the loss of prey due to predation. In contrast, below the diagonal, where $i>j$, then $a_{ij}>0$ as these rates are related to the benefit which
predators gain from feeding on prey.

Let $\mathbf{x}$ be the vector of population densities, $X_i$, $i=1,\ldots,n$, so that
\begin{equation} 
\mathbf{X}^T = \begin{bmatrix} X_1 & X_2 & X_3 & \ldots & X_n \end{bmatrix},
\label{equ:Xvec}
\end{equation}
and let $\mathbf{b}$ be the vector of growth/death rates, $b_i$, $i=1,\ldots,n$, so that
\begin{equation}
\mathbf{b}^T = 
\begin{bmatrix}
b_1 & b_2 & b_3 & \dots & b_{n}
\end{bmatrix} =
\begin{bmatrix}
b_1 & -d_1 & -d_2 & \ldots & -d_{n-1}
\end{bmatrix}.
\label{equ:bd}
\end{equation}
In Eq. \eqref{equ:bd}, $b_1$ represents the birth rate associated with the basal species, $X_1$, while $d_i$, $i = 1, \ldots, n-1$, represents the death rate of the non-basal intermediate and top predator species, $X_2,\ldots, X_{n}$. Due to the food chain structure, there is only one basal species, which is the only species in the system with a birth rate. According to the trophic interactions within the food chain, the interaction matrix $\bf A$ is given by
\begin{equation}
\mathbf{A} =
\begin{bNiceMatrix}[columns-width=auto]
-a_{11} & -a_{12} & 0 & 0 & \dots & 0 \\
a_{21} & -a_{22} & -a_{23} & 0 & \dots & 0 \\
0 & a_{32} & -a_{33} & -a_{34} & \dots & 0 \\
\vdots & \vdots & {\rotatebox{73}{$\vdots$}} & {\rotatebox{73}{$\vdots$}} & {\rotatebox{73}{$\vdots$}} & \vdots \\
0 & \dots & 0 & a_{n-1,n-2} & -a_{n-1,n-1} & -a_{n-1,n} \\
0 & \dots & 0 & 0 & a_{n,n-1} & -a_{nn} 
\end{bNiceMatrix}. 
\label{A:Interaction_matrix_symmetric_tridiag}
\end{equation}
The diagonal elements, $-a_{ii}$, represent self-regulation of each species. With the exception of the basal species, which does not act as a predator, and the top predator, which does not serve as a prey, each species in the food chain interacts with exactly two other species. One interaction is as a prey species, while the other interaction is as a predator species.  Consequently, all elements of $\mathbf{A}$ lie on the diagonal, the lower subdiagonal, and the upper superdiagonal.

Using the vectors and matrix defined in Eqs. \eqref{equ:Xvec}-\eqref{A:Interaction_matrix_symmetric_tridiag}, the system of equations given by Eq. \eqref{equ:L-V} can be rewritten as
\begin{equation}
\dot{\mathbf{X}}=\mathbf{D} \left [\mathbf{b}+\mathbf A \mathbf{X}\right ], \label{eq:system}
\end{equation}
where $\mathbf{D}$ is defined as 
\begin{equation}
\mathbf{D} =
\begin{bNiceMatrix}[columns-width=auto]
X_1 & 0 & 0 & \dots & 0 \\
0 & X_2 & 0 & \dots & 0 \\
0 & 0 & X_3 & \dots & \vdots \\
\vdots & \vdots & \vdots & \ddots & 0 \\
0 & 0 & \dots& 0& X_n
\end{bNiceMatrix}.
\end{equation}
Equilibrium solutions can be found by setting the right-hand side of Eq. (\ref{eq:system}) equal to zero which leads to
\begin{equation}
\mathbf {b}+\mathbf A\mathbf {X}=\mathbf {0}, 
\end{equation}
which can be rearranged as
\begin{equation}
\mathbf A\mathbf {X}=-\mathbf {b}.
\label{eq:exb1}
\end{equation}
While the invertibility of the matrix $\mathbf A$ (Eq. \eqref{A:Interaction_matrix_symmetric_tridiag}) ensures that a solution \( \mathbf {x} \) exists, it is not enough to guarantee that the solution is biologically meaningful. In particular, for a coexistence equilibrium to be valid, one needs the population densities of all species to be positive. Moreover, we require that the coexistence equilibrium is dynamically stable to ensure persistence. Importantly, consider the food chain model given by Eq. (\ref{equ:L-V}) with rates as shown in Eq. (\ref{A:Interaction_matrix_symmetric_tridiag}). If there exists a positive equilibrium, then as long as $a_{ij}>0$, $a_{11}>0$, and $a_{ii}\geq 0$, $i=2\ldots n$, then the equilibrium is asymptotically stable and the entire positive orthant is in the domain of attraction \citep{harrison1979}.

Gard and Hallam \citep{gard1979persistence} investigated the persistence-extinction mechanisms of Lotka-Volterra food chains, demonstrating that species persistence depends on interspecific interactions, basal-level self-regulation, and food chain length. They showed that persistence is associated with the existence of a feasible interior equilibrium, irrespective of local stability. While elegant, their framework restricts self-regulation to only the basal species ($a_{ii}= 0$, $i=2\ldots n$). 

Self-regulation is an essential ecological mechanism driven by several factors, including intraspecific competition and space limitation. However, extending the model of Gard and Hallam by incorporating self-regulation across all trophic levels substantially increases the analytical complexity of the problem.  To overcome the analytical difficulties in deriving explicit persistence criteria, we consider a simplified model, which we describe in the following section. In Sections \ref{sec:twoSpcs_Chain} and \ref{sec:Log_Chain}, we compare the foundational and simplified food chain models. 

\subsection{Simplified Food Chain Model}\label{sec:LvreduceM}
In our previous work \citep{vafaie2025exploring}, we were able to accurately predict species extinction when we replaced the individual birth, death, self-regulation and interaction rates with their rate sums. As a way to tackle the analytical difficulties Gard and Hallam confronted, we have
drawn inspiration from our results to create a simplified food chain model in which we replace the  individual self-regulation, interaction strengths, or death rates with the rate averages. While our previous study utilized rate sums, replacing individual parameters in an explicit dynamical system with their averages preserves the sums while maintaining the appropriate per-species scale. This allows one to directly compare results across food chains of different lengths. Although the findings of Vafaie et al. \citep{vafaie2025exploring} were developed for cascade models, the underlying principle suggests that this simplifying approach still maintains fundamental information about food chain system dynamics.

We introduce a common value for all the self-regulation terms given as
\begin{equation}
R = \frac{1}{n} \sum_{i=1}^{n} a_{ii}.
\label{eq:Reqn}
\end{equation}
The averages of the $n-1$ lower diagonal rates, $a_{i,i-1}$ (related to the benefit that predators gain from feeding on prey), and the $n-1$ upper diagonal rates, $a_{i,i+1}$, (related to the loss of prey due to predation) are respectively given as
\begin{equation}
L = \frac{1}{n - 1} \sum_{i=2}^{n} a_{i, i-1} \quad {\rm and} \quad U = \frac{1}{n - 1} \sum_{i=1}^{n-1} a_{i, i+1},
\label{eq:LUeqn}
\end{equation}
%and
%\begin{equation}
%U = \frac{1}{n - 1} \sum_{i=1}^{n-1} a_{i, i+1},
%\end{equation}
and the average of the $n-1$ death rates, $d_i$, associated with the intermediate and top predator species is given by
\begin{equation}
D = \frac{1}{n - 1} \sum_{i=1}^{n-1} d_{i}.\label{eq:Daverage}
\end{equation}
Since there is only a single basal species, then the birth rate used in the simplified model, $B$, is the same as the birth rate used in the foundational model, so that $B=b_1$.

Rather than using the original interaction matrix, \( \mathbf{A} \), which includes all of the individual self-regulation and predator-prey interaction rates (Eq. \eqref{A:Interaction_matrix_symmetric_tridiag}),  the simplified model uses a new interaction matrix where each of the self-regulation rates are replaced with their average value, \(R\), and each of the predator-prey rates on the lower subdiagonal and upper superdiagonal are replaced respectively with their average values, $L$ and $U$.
The interaction matrix for the simplified model is thus given by 
\begin{equation}
\mathbf {A} = 
\begin{bNiceMatrix}[columns-width=auto]
    -R & -U & 0 & 0 & \dots & 0 \\
    L & -R & -U & 0 & \dots & 0 \\
    0 & L & -R & -U & \dots &0\\
    \vdots & \vdots & \ddots & \ddots & \ddots & \vdots \\
    0&\dots&0&L&-R&-U\\
    0 & \dots &0&0& L & -R
\end{bNiceMatrix}. \label{eq:LUR}
\end{equation}
Similarly, the birth/death vector for the simplified model is now 
\begin{equation}
\mathbf{b}^T = 
\begin{bmatrix}
B & -D & -D & \ldots & -D
\end{bmatrix}.
\label{equ:bdnew}
\end{equation}
This simplification now makes it possible to derive an analytical solution for the coexistence equilibrium, allowing the population densities of all species in a food chain of arbitrary length to be determined explicitly. As shown previously, the coexistence equilibrium of Eq.~\eqref{eq:exb1} is obtained by solving
\[
\mathbf{A}\mathbf{X}=-\mathbf{b}.
\]

To find solutions $\mathbf{X}$ of Eq. \eqref{eq:exb1}, we perform an $\mathbf{A} = \mathbf{L}\mathbf{U}$  decomposition for the matrix $\mathbf{A}$ of Eq. \eqref{eq:LUR}. Following Appendix \eqref{sec:Appen}, the $\mathbf{L}$ and $\mathbf{U}$ matrices are given as 
\begin{equation}
\mathbf{L}=\begin{bNiceMatrix}[columns-width=auto]
    1&0&0&0&\dots&0\\
    L/\widetilde{d}_1&1&0&0&\dots&0\\
    0&L/\widetilde{d}_2&1&0&\dots&0\\
    \vdots&\vdots&{\rotatebox{70}{$\vdots$}}&{\rotatebox{67}{$\vdots$}}&\vdots&\vdots\\
    0&\dots&0&L/\widetilde{d}_{n-2}&1&0\\
    0&\dots&0&0&L/\widetilde{d}_{n-1}&1
\end{bNiceMatrix}\label{eq:Ln}
\end{equation}
and
\begin{equation}
\mathbf{U}=\begin{bNiceMatrix}[columns-width=auto]
    \widetilde{d}_1&-U&0&0&\dots&0\\
    0&\widetilde{d}_2&-U&0&\dots&0\\
    0&0&\widetilde{d}_3&-U&\dots&0\\
    \vdots&\vdots&\vdots&\ddots&\ddots&\vdots\\
    0&\dots&0&0&\widetilde{d}_{n-1}&-U\\
    0&\dots&0&0&0&\widetilde{d}_n
\end{bNiceMatrix}.\label{eq:AppU1}
\end{equation}
Using Eqs. \eqref{eq:recursiveapp} and \eqref{eq:LUR}, the recursive equation for $\widetilde{d}_k$ is given as
\begin{equation}
    \widetilde{d}_{k+1} = -R + \frac{LU}{\widetilde{d}_k}, \, \text{for} \, k = 1, \ldots, n-1, \, \text{with} \, \widetilde{d}_{1} = -R.
    \label{eq:recursive}
\end{equation}

The benefit of performing the $\mathbf{L}\mathbf{U}$ decomposition is that the system $\mathbf{A}\mathbf{X}=-\mathbf{b}$ is transformed into $\mathbf{L}\mathbf{U}\mathbf{X}=-\mathbf{b}$. Because $\mathbf{L}$ and $\mathbf{U}$ are lower triangular and upper triangular matrices respectively, the solution, $\mathbf{X}$, to the original problem can be found by solving two simpler triangular systems. The method consists of first solving $\mathbf{L}\boldsymbol{\rho}=-\mathbf {b}$ using forward-substitution, followed by solving $\mathbf{U}\mathbf{X}=\boldsymbol{\rho}$ using back-substitution.

Substitution of Eqs. \eqref{equ:bdnew} and \eqref{eq:Ln} into $\mathbf{L}\boldsymbol{\rho}=-\mathbf {b}$ leads to the system
\begin{equation}
\begin{bNiceMatrix}[columns-width=auto]
    1&0&0&0&\dots&0\\
    L/\widetilde{d}_1&1&0&0&\dots&0\\
    0&L/\widetilde{d}_2&1&0&\dots&0\\
    \vdots&\vdots&{\rotatebox{70}{$\vdots$}}&{\rotatebox{67}{$\vdots$}}&\vdots&\vdots\\
    0&\dots&0&L/\widetilde{d}_{n-2}&1&0\\
    0&\dots&0&0&L/\widetilde{d}_{n-1}&1
\end{bNiceMatrix}
\begin{bmatrix}
    \rho_1 \\
    \rho_2 \\
    \vdots \\
    \rho_n
\end{bmatrix}
=
\begin{bmatrix}
    -B \\
    D \\
    \vdots \\
    D
\end{bmatrix}.
\label{dro=b1}
\end{equation}
The solution, $\boldsymbol{\rho}$, can be found systematically starting with the first equation which shows that
\begin{equation}
\rho_1 = -B. 
\label{equ:ro1}\end{equation}
By substituting the value of $\rho_1$ from Eq. \eqref{equ:ro1} into the second equation, one can solve for $\rho_2$ as
\begin{equation}
    \rho_2=D-\frac{L}{\widetilde{d_1}}\rho_1=D+\frac{BL}{\widetilde{d_1}}.\\
    \label{Rho2:DlRD1}
\end{equation}
Proceeding in the same manner, one equation after another, one finds that
\begin{align}
\rho_3&=D\left (1-\frac{L}{\widetilde{d_2}}\right )-\frac{BL^2}{\widetilde{d_1}\widetilde{d_2}},\\
\nonumber\\
\rho_4&=D\left (1-\frac{L}{\widetilde{d_3}}+\frac{L^2}{\widetilde{d_2}\widetilde{d_3}}\right )+\frac{BL^3}{\widetilde{d_1}\widetilde{d_2}\widetilde{d_3}},
\label{eq:ro3n}\end{align}
with a general form for $\rho_k$, for $k=3,\ldots, n$, given as
\begin{align}
\rho_k=D\left (1-\frac{L}{\widetilde{d}_{k-1}}+\frac{L^2}{\widetilde{d}_{k-2}\widetilde{d}_{k-1}}+\ldots+(-1)^{k-2}\frac{L^{k-2}}{\prod_{i=2}^{k-1}\widetilde{d}_i}\right )+(-1)^k\frac{BL^{k-1}}{\prod_{i=1}^{k-1}\widetilde{d}_i}.
\label{eq:rhokgen}
\end{align}
If one lets $P_{j}^{k}=\prod_{i=j}^{k}\widetilde{d_i}$, with $P_{j}^{k}=1$ when $j>k$, then Eq. \eqref{eq:rhokgen} can be expressed more concisely as
\begin{equation}
\rho_k=D\left (\sum_{i=0}^{k-2}(-1)^{i}\frac{L^i}{P_{k-i}^{k-1}}\right )+(-1)^{k}\frac{L^{k-1}}{P_{1}^{k-1}}B.\label{eq:rho_k}
\end{equation}

Having obtained the general expression for each component, $\rho_k$, of $\boldsymbol{\rho}$, we substitute Eqs. \eqref{eq:AppU1} and \eqref{eq:rhokgen} into $\mathbf{U}\mathbf{X}=\boldsymbol{\rho}$ and obtain the system
\begin{equation}
\begin{bNiceMatrix}[columns-width=auto]
    \widetilde{d}_1&-U&0&0&\dots&0\\
    0&\widetilde{d}_2&-U&0&\dots&0\\
    0&0&\widetilde{d}_3&-U&\dots&0\\
    \vdots&\vdots&\vdots&\ddots&\ddots&\vdots\\
    0&\dots&0&0&\widetilde{d}_{n-1}&-U\\
    0&\dots&0&0&0&\widetilde{d}_n
\end{bNiceMatrix}
\begin{bmatrix}
    X_1 \\
    X_2 \\
    \vdots \\
    X_n
\end{bmatrix}
=
\begin{bmatrix}
    \rho_1 \\
    \rho_2 \\
    \vdots \\
    \rho_n
\end{bmatrix}.\label{eq:duxr0}
\end{equation}
The solution, $\mathbf{X}$, can be found systematically starting with the last equation which shows that
\begin{equation}
X_{n}=\frac{\rho_n}{\widetilde{d}_n}.\label{eq:Xn}
\end{equation}
By substituting the value of $X_n$ from Eq. \eqref{eq:Xn} into the $(n-1)^{\rm{th}}$ equation, one can solve for $X_{n-1}$ as
 \begin{align}
X_{n-1}=\frac{\rho_{n-1}}{\widetilde{d}_{n-1}}+U\frac{\rho_{n}}{\widetilde{d}_{n-1}\widetilde{d}_{n}}.
\label{eq:X_n-1}\end{align}
Proceeding in the same manner, one equation after another, one finds that
\begin{align}
X_{n-2}&=\frac{\rho_{n-2}}{\widetilde{d}_{n-2}}+U\frac{\rho_{n-1}}{\widetilde{d}_{n-2}\widetilde{d}_{n-1}}+U^2\frac{\rho_{n}}{\widetilde{d}_{n-2}\widetilde{d}_{n-1}\widetilde{d}_{n}},\\
\nonumber\\
X_{n-3}&=\frac{\rho_{n-3}}{\widetilde{d}_{n-3}}+U\frac{\rho_{n-2}}{P_{n-3}^{n-2}}+U^2\frac{\rho_{n-1}}{P_{n-3}^{n-1}}+U^3\frac{\rho_{n}}{P_{n-3}^{n}},
\end{align}
with a general form for $X_k$, $k=1,\ldots,n$ for $n\geq 2$, given as
\begin{equation}
X_{k}=\sum_{i=0}^{n-k}U^i\frac{\rho_{k+i}}{P_k^{k+i}},
\label{eq:Xk}
\end{equation}
with $P_j^k$ defined as above.

Additionally, it is worth noting that, using the cross-ratio method, it is possible to solve the recursive equation given by Eq. \eqref{eq:recursive} for $\widetilde{d}_k$. The solution derivation, detailed in Appendix \eqref{sec:AppenB}, shows that
\begin{equation}
    \widetilde{d}_k=\frac{\alpha^{k+1}-\beta^{k+1}}{\alpha^{k}-\beta^{k}},\label{eq:dktildeq}
\end{equation}
where
\begin{equation}
    \alpha=\frac{-R+\sqrt{R^2+4LU}}{2} \quad {\rm and} \quad \beta=\frac{-R-\sqrt{R^2+4LU}}{2}.\label{eq:alpha_beta}
\end{equation}
Importantly, with Eq. \eqref{eq:Xk} this provides a completely analytical, closed-form solution for $X_k$. 

Since $R, L, U > 0$, Eq.~\eqref{eq:alpha_beta} implies $\alpha > 0 > \beta$ with $|\beta| > \alpha$, so $|\beta|^k > \alpha^k$ for $k \ge 1$. Because $\beta < 0$, the quantity $\alpha^k - \beta^k$ is positive for odd values of $k$ and is negative for even values of $k$. This means that the numerator and denominator of $\tilde{d}_k$ in Eq.~\eqref{eq:dktildeq} will always have opposite signs. Thus, $\tilde{d}_k < 0$ for all values of $k$. This  guarantees that no pivot of $\mathbf{U}$ will ever vanish and therefore the $\mathbf{LU}$ decomposition described in Appendix~\ref{sec:Appen} exists for food chains of any length, $n$.

These explicit, closed-form solutions provide insights into the rate-based conditions for species survival at different trophic levels in the food chain. The solution also provides the condition by which all species will persist; this condition is made explicit in Section \ref{sec:basal-length}. Complex ecosystems can often be decomposed into interconnected food chain modules. Therefore, our analytical framework  establishes a baseline for understanding persistence in more complicated food webs.

\subsection{Basal Coexistence as a Function of Chain Length}\label{sec:basal-length}
In Section  \ref{sec:FCModel}, it was noted that for a coexistence equilibrium to be valid, one needs the population densities of all species to be positive. This requires $X_k > 0$ for all $k = 1, \ldots, n$. With $\mathbf{A}$ and $\mathbf{b}$ given by Eqs. (\ref{eq:LUR})-(\ref{equ:bdnew}), rows $2, \ldots, n$ of $\mathbf{A}\mathbf{X}=-\mathbf{b}$ for the  simplified model has the form
\begin{equation}
     X_{k-1} =\frac{
     1
     }{L}\left ( D + R X_k + U X_{k+1}\right ), \, \text{with } X_{n+1} \equiv 0.
\end{equation}
With $L, D > 0$ and $R, U \ge 0$, if $X_k > 0$ and $X_{k+1} \ge 0$, then $X_{k-1} > 0$. If one starts at the top predator with $X_n > 0$, then moving inductively down the food chain  reduces the coexistence requirement to a single biconditional statement:
\begin{equation}
X_k > 0, \,\, k = 1, \ldots, n \iff X_n > 0. \label{eq:reduce_Xn}
\end{equation}

 The argument relies only on the positivity of $L$ and $D$, and the non-negativity of $R$ and $U$. Therefore, Eq. (\ref{eq:reduce_Xn}) also holds for the foundational model with individual, heterogeneous rates. Evaluating $X_n = \rho_n / \tilde{d}_n$ (Eq. (\ref{eq:Xn})) using Eqs. (\ref{eq:rho_k}) and (\ref{eq:dktildeq}) gives an explicit form of the persistence criterion in terms of the ratio of the basal birth rate to the mean predator death rate, $B/D$.

\begin{proposition}\label{prop:basal}
Let $R, L, U, B, D > 0$, and let $\alpha, \beta$ be as given in Eq.~\eqref{eq:alpha_beta}. Set $\Delta = \sqrt{R^2 + 4LU}$ and $\mu = -\beta = (R + \Delta)/2$. All $n$ species of the simplified food chain model coexist if and only if
\begin{equation}\label{eq:theta_n}
    \frac{B}{D} > \theta_n := \sum_{m=1}^{n-1} \frac{|\delta_m|}{L^m}, \qquad |\delta_m| = \frac{\mu^{m+1} + (-1)^m \alpha^{m+1}}{\Delta},
\end{equation}
where $\delta_m = \det A_m$ is the leading $m \times m$ minor of $A$, and $|\delta_m|$ satisfies the recurrence $|\delta_m| = R|\delta_{m-1}| + LU|\delta_{m-2}|$ with initial values $|\delta_0| = 1$ and $|\delta_1| = R$.
\end{proposition}
There are several interesting ecological properties exhibited by the threshold $\theta_n$. They are outlined below, with details of the derivation of $\theta_n$ and the properties provided in Appendix \ref{sec:app-basal}. 

\paragraph{Small food chain lengths and vanishing self-regulation}
For a two-species chain, Eq. (\ref{eq:theta_n}) reduces to $\theta_2 = R/L$. The predator persistence condition is $B/D > R/L$. For three species, one has $B/D > R/L + (R^2 + LU)/L^2$. In the limit of vanishing self-regulation when $R \to 0^+$, the threshold $\theta_n >0$ for all $n \ge 3$. As an example, $\theta_3 \to U/L$ so that $B/D > U/L$. Predation loss $U$ induces a baseline energy requirement on the food chain.

\paragraph{Monotonicity and marginal trophic cost}
Each term in the summation given by Eq.~\eqref{eq:theta_n} is positive. Therefore, $\theta_n$ increases monotonically with $n$. As a consequence, a parameter combination that supports an $n$-species food chain will automatically support any shorter food chain. Each individual term in the summation, $|\delta_m|/L^m = \theta_{m+1} - \theta_m$, gives the marginal increase in $B/D$ that is required to support an additional species on top of an existing food chain with $m$ species. 

\begin{figure}[t]
    \centering
    \includegraphics[width=0.95\textwidth]{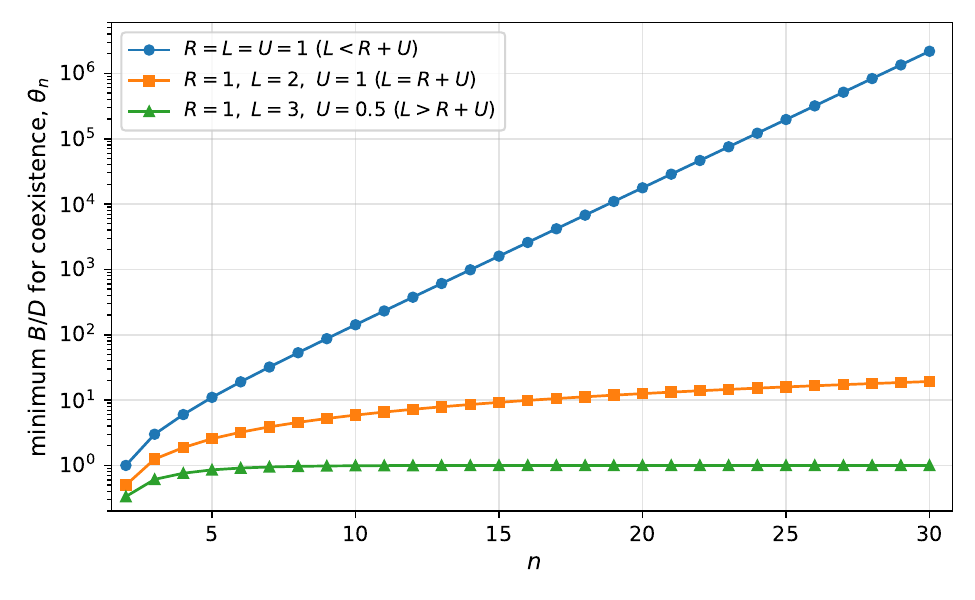}
    \caption{Coexistence threshold, $\theta_n$ (Eq. (\ref{eq:theta_n})), as a function of food chain length, $n$, across three asymptotic regimes ($L < R+U$, $L=R+U$, and $L>R+U$). }
    \label{fig:theta_n}
\end{figure}

\paragraph{Asymptotic behavior of long food chains}
As the length of the food chain, $n$, becomes large, $\theta_n$ is governed by the ratio $\mu/L$, which satisfies the biconditional statement $\mu > L \iff L < R + U$. In particular, as $n\to\infty$, the behavior of $\theta_n$, can be separated into the following three asymptotic regimes:
    \begin{align}
        L < R + U: \quad & \theta_n \simeq \frac{\mu L}{\Delta(\mu - L)}\left(\frac{\mu}{L}\right)^n \quad (\text{geometric growth}), \label{eq:theta_geom} \\
        L = R + U: \quad & \theta_n \simeq \frac{L}{R + 2U}\,n \quad (\text{linear growth}), \label{eq:theta_lin} \\
        L > R + U: \quad & \theta_n \to \theta_\infty = \frac{R + U}{L - R - U} \quad (\text{saturation}). \label{eq:theta_sat}
    \end{align}
Figure \ref{fig:theta_n} shows how the exact coexistence threshold, $\theta_n$ (Eq. (\ref{eq:theta_n})), varies with the length of the food chain across these three different regimes. The results show how a fixed $B/D$ ratio determines the maximum sustainable food chain length $n_{\max}$. The three scaling laws describe the asymptotic limit of $\theta_n$. However, because the terms proportional to $(-\alpha/L)^m$ decay rapidly, there is a noticeable separation between the regimes for shorter food chains, as seen in Fig. \ref{fig:theta_n}. \\

Ecologically, these curves show that the interplay between predator gains, $L$, and the combined losses due to self-regulation and predation, $R+U$, determines whether or not food chains are energy-limited. When energy conversion is insufficient, $L < R + U$, and the compounding trophic losses require exponentially higher basal productivity, $B/D$. Persistence is therefore more likely to occur in shorter food chains. At the balance point when $L=R+U$, each additional trophic level imposes a constant, additive energetic demand on the basal species. Lastly, when predator gains are greater than the combined losses so that $L > R + U$, then once $B/D > \theta_{\infty}$ (Eq. (\ref{eq:theta_sat})), food chains are no longer limited by the basal supply. Importantly, if $R$, $L$, and $U$ are drawn independently and uniformly from a common interval, then the condition $L > R + U$ occurs with probability $1/6$. In this situation, the most likely outcome is collapse of the upper-trophic species in long food chains.

By simplifying the individual rates of the foundational model into averaged rates in the simplified model, we have introduced a modeling trade-off between analytical tractability and maintaining fidelity to the exact parameter values. To assess the validity of this modeling choice, we have compared the predictions of the full, individual-rate foundational model against those of the average-rate simplified model. Section~\ref{sec:twoSpcs_Chain} shows an explicit analytical comparison for the two-species chain, and Section~\ref{sec:Log_Chain} presents a comprehensive numerical comparison validating the simplified model against the full model for longer chains.

\section{Comparison of the Foundational and Simplified Food Chain Models: Two Species}\label{sec:twoSpcs_Chain}

The coexistence equilibrium for both the  foundational and simplified Lotka-Volterra food chain models are found by solving Eq. \eqref{eq:exb1}. The difference between the two models lies in the specific form of the matrix $\mathbf{A}$ and the vector $\mathbf{b}$. 
Following Eq. \eqref{A:Interaction_matrix_symmetric_tridiag}, the two species interaction matrix is given as
\begin{equation}
\mathbf{A} =
\begin{bmatrix}
    -a_{11} & -a_{12} \\
    a_{21} & -a_{22}
    \label{equ:Aa2spc}
\end{bmatrix}.
\end{equation}
In the simplified model, the interaction matrix is given by Eq. \eqref{eq:LUR}, and the rates contained in the matrix are formed by averaging the individual, independent rates of the foundational model according to Eqs. \eqref{eq:Reqn} and \eqref{eq:LUeqn}. The interaction matrix is thus
\begin{equation}
\mathbf{A} =
\begin{bmatrix}
    -R & -U \\
    L & -R
\end{bmatrix},
\label{eq:Alr2spc}
\end{equation}
where \( R = (r_1 + r_2)/{2} \).
Because there are only two species, the interaction matrices contain a single upper-diagonal and a single lower-diagonal element. Therefore, the average upper- and lower-diagonal rates are equal to the individual rates themselves.

Uniquely in the two-species case, the foundational model interaction matrix can be expressed partially using terms of the simplified model. The matrix is given by
\begin{equation}
\mathbf{A} =
\begin{bmatrix}
    -r_1 & -U\\
    L & -r_2
\end{bmatrix},
\label{eq:FIM}
\end{equation}
where the distinct $r_1$ and $r_2$ are associated with the self-regulation of the prey and predator species, respectively, and where $U$ and $L$ denote the interaction rates between the prey and predator. 

Since there is a single prey species and a single predator species, the average birth and death rates  are equal to the individual rates, so that $b = B$ and $d = D$. The  $\mathbf{b}$ vector is identical for both models, and is given by
\begin{equation}
    \mathbf{b} = 
    \begin{bmatrix}
        B \\ -D
    \end{bmatrix}.
    \label{eq:2spb}
\end{equation}

To find the coexistence equilibrium, the system $\mathbf{A}\mathbf{X}=-\mathbf{b}$ must be solved. For the foundational model, the system is given as 
\begin{equation}
\begin{bmatrix}
    -r_1 & -U \\
    L & -r_2
\end{bmatrix}
\begin{bmatrix}
    X_1 \\[3pt] X_2
\end{bmatrix}
=
\begin{bmatrix}
    -B \\ D
\end{bmatrix},
\label{eq:FullModel2sp1}
\end{equation}
For a two species system, Eq. \eqref{eq:FullModel2sp1} can be easily solved to find the coexistence equilibrium, which is given by
\begin{align}
    X_1=\frac{Br_2+DU}{r_1r_2+LU}\label{eq:X_12spF},\\
    \nonumber\\
    X_2=\frac{BL-Dr_1}{r_1r_2+LU}\label{eq:X_22spF}.
\end{align}
Similarly, for the simplified model, the system is given as
\begin{equation}
\begin{bmatrix}
    -R & -U \\
    L & -R
\end{bmatrix}
\begin{bmatrix}
    X_1 \\[3pt] X_2
\end{bmatrix}
=
\begin{bmatrix}
    -B \\ D
\end{bmatrix},
\label{eq:FullModel2sp}
\end{equation}
and the coexistence equilibrium is found to be 
\begin{align}
    X_1=\frac{BR+DU}{R^2+LU}\label{eq:X_12spR},\\
    \nonumber\\
    X_2=\frac{BL-DR}{R^2+LU}\label{eq:X_22spR}.
\end{align}

From the expressions for $X_1$ and $X_2$ it is clear that differences between the individual rates of the foundational model and the averaged rates of the simplified model may lead to persistence in one model and species extinction in the other model. To evaluate the performance of the simplified model, we compare the equilibrium population densities of both models to determine whether the model predictions of persistence or extinction agree across the two models.

Equations \eqref{eq:X_12spF} and \eqref{eq:X_12spR} show that $X_1>0$ in both models regardless of the parameter values. The basal, prey species will always survive. Comparison of Eqs. \eqref{eq:X_22spF} and \eqref{eq:X_22spR} shows a positive denominator for the $X_2$ equilibrium. Therefore, the survival of the predator species, is determined by the numerator being positive or negative. To ensure persistence, one must have $BL>Dr_1$ in the foundational model and $BL>DR$ in the simplified model. 

Rewriting these conditions, one finds that $BL/D>r_1$ for the foundational model, while $BL/D>R$ for the simplified model. The latter is the same condition as was found for two species in Section \ref{sec:basal-length}.
Substituting $R$ using \( R = (r_1 + r_2)/{2} \), and rewriting $r_1$ as $(r_1+r_1)/2$, the conditions which guarantee a biological coexistence equilibrium for the foundational and simplified models are respectively
\begin{equation}
\frac{BL}{D} > \frac{r_1+r_1}{2} \quad  {\rm and} \quad \frac{BL}{D} > \frac{r_1+r_2}{2}.
\label{eq:ineq}
\end{equation}
It is clear that when \( r_1 \) and \( r_2 \) differ significantly, one inequality of Eq. \eqref{eq:ineq} may be satisfied while the other inequality is not. This scenario corresponds to the persistence of \( X_2 \) in one model and its extinction in the other.

This discrepancy in model accuracy is associated with two situations: (1) \(X_2\) survives in the foundational model and goes extinct in the simplified model, and (2) \(X_2\) survives in the simplified model and goes extinct in the foundational model. In the first case,
\begin{equation}
r_1 < \frac{BL}{D} < \frac{r_1 + r_2}{2}. \label{eq:X_2siF}
\end{equation} 
whereas in the second case,
\begin{equation}
\frac{r_1 + r_2}{2} < \frac{BL}{D} < r_1, \label{eq:X2siR}
\end{equation}
To evaluate the performance of the simplified model, we randomly choose values for the rates, \( r_1 \) and \( r_2 \), and check the accuracy of the simplified model across a wide range of rates. If the rates are chosen from a very narrow interval, then the values of $r_1$ and $R$ will be very close to one another, and we expect to see excellent agreement between the two models. As the interval widens, we expect to see differences between the models with respect to extinction and persistence outcomes. To fully understand when the models disagree we have computed the probability density function for $BL/D$.

\subsection{Probability Density Function (PDF) of $B$, $L$, and $D$}\label{sec:pdf_bld}
To study the effect of interval width on model accuracy across a wide range of rate values, we introduce a global parameter \( s>0 \) and a shared interval width, $w$, satisfying \( 0<w\leq s \). Separate center values are chosen for the five rate types indexed by $k\in\{b,d,r,u,l \}$: birth rate ($c_b$), death rate ($c_d$), self-regulation rates associated with the diagonal elements of the interaction matrix ($c_r$), and the two different predation interactions associated with the elements of the interaction matrix above and below the diagonal ($c_u$ and $c_l$). For each rate type, $k$, an independent center value, $c_k$, is drawn uniformly from $[\frac{w}{2},s+\frac{w}{2}]$ so that
\begin{equation}
c_k = \frac{w}{2} + s \times \, \mathcal{U}_{1,k}, \quad \mathcal{U}_{1,k} \sim \text{Unif}\,[0,1].\label{eq:C_iCenter}
\end{equation}

Next, each individual rate belonging to type $k$ is drawn independently from the interval $[c_k-\frac{w}{2},c_k+\frac{w}{2}]$. This interval has width, $w$, and is centered at that type's specific center value, where the $\frac{w}{2}$ offset in Eq. (\ref{eq:C_iCenter}) ensures that the lower endpoint $c_k-\frac{w}{2}=s \times \, \mathcal{U}_{1,k}$ is non-negative. For instance, birth rates are drawn from $[c_b-\frac{w}{2},c_b+\frac{w}{2}]$,  death rates are drawn from $[c_d-\frac{w}{2},c_d+\frac{w}{2}]$, and similarly for the three remaining rate types.   Denoting an individual rate of type $k$ by $y$, its value is given as 
\begin{equation}
y = c_k - \frac{w}{2} + w \times  \mathcal{U}_2, \quad \mathcal{U}_2 \sim \text{Unif}\,[0,1],
\label{eq:random_interval_value}
\end{equation}
where $\mathcal{U}_{1,k}$ and $\mathcal{U}_2$ are independent so that $y\in [c_k-\frac{w}{2},c_k+\frac{w}{2}]$, remains non-negative for every $k\in\{b,d,r,u,l \}$.

To find the PDFs of $B$, $L$, and $D$, we rewrite Eq. \eqref{eq:random_interval_value} as 
\begin{equation}
y = G + H,\label{eq:r_i}
\end{equation}
where $G = c_k - \frac{w}{2}$, and $H = w \times \mathcal{U}_2, \quad \mathcal{U}_2 \sim \text{Unif}\,[0,1]$.
Based on the definition of  \(c_k\) in Eq.~\eqref{eq:C_iCenter}, one can see that \(G \sim \text{Unif}\,[0, s]\). In addition, \(H \sim \text{Unif}\,[0, w]\). Therefore, the PDF of \(G\) is \(f_G(g)=\frac{1}{s}\), for $0\leq g \leq s$, and the PDF of \(H\) is \(f_H(h)=\frac{1}{w}\), for $0\leq h \leq w$. To find the PDF of  $y=G+H$, we compute the convolution integral of the two independent distributions
\begin{equation}
f_Y(y) = \int_{-\infty}^{+\infty} f_G(g) \, f_H(y - g) \, dg = \int_{-\infty}^{+\infty} \frac{1}{sw} \, dg.\label{eq:fy=fafb}
\end{equation}
Given that \(0 < g < s\) and \(0 < y - g < w\) in Eq.~\eqref{eq:fy=fafb}, the integrand of Eq.~\eqref{eq:fy=fafb} is only non-zero when both conditions are met, which restricts the integration limits to \(\max(0, y - w) < g < \min(s, y)\). 
Evaluation of the integral is straightforward and one finds that the PDFs of \( B \), \( D \), and \( L \) are each given by 
\begin{equation}
f_Y(y) =
\begin{cases}
\displaystyle \frac{y}{sw}, & \text{if } 0 < y < w, \\[10pt]
\displaystyle \frac{1}{s}, & \text{if } w \leq y \leq s, \\[10pt]
\displaystyle \frac{s - y + w}{sw}, & \text{if } s < y < s + w, \\[10pt]
\displaystyle 0, & \text{otherwise}
\end{cases}
\label{piecewise_f:BL_over_D}
\end{equation}
Note that this PDF is trapezoidal with linear components at the ends and a uniform component in the middle (or triangular if $s=w$). If $w$ is very small then this non-uniform PDF becomes essentially uniform.

Since $B$, $L$, and $D$ are random variables, each of which has a non-uniform PDF given by Eq. \eqref{piecewise_f:BL_over_D}, one can compute the PDF for the random variable $Z=BL/D$. With this PDF in hand, one can then determine the probability of satisfying the two conditions which guarantee coexistence of all species in the foundational and simplified models (Eqs. \eqref{eq:X_2siF} and \eqref{eq:X2siR}). In particular, one can determine the probability that coexistence is achieved in one model but not the other.

When $B$, $L$, and $D$ are sampled according to the non-uniform distribution outlined above, the product and quotient distributions for $Z=BL/D$
generate complicated piecewise integrals that are analytically unwieldy. However, sampling $B$, $L$, and $D$ independently from a uniform distribution over $[0,s+w]$ leads to a tractable analytical form.
As shown by Figure~\eqref{fig:prob_inconsistency,Fig1}, numerical simulations confirm that when \(B\), \(L\), and \(D\) are sampled uniformly from \([0, s + w]\), there is a negligible difference in the probability of model inconsistency compared to when \(B\), \(L\), and \(D\) are sampled from the non-uniform distribution. This is particularly true when $w\leq 2.5$. We therefore use the uniform PDF for $Z=BL/D$ as an analytical proxy.
\begin{figure}[t!]
    \centering
    \includegraphics[width=0.9\textwidth]{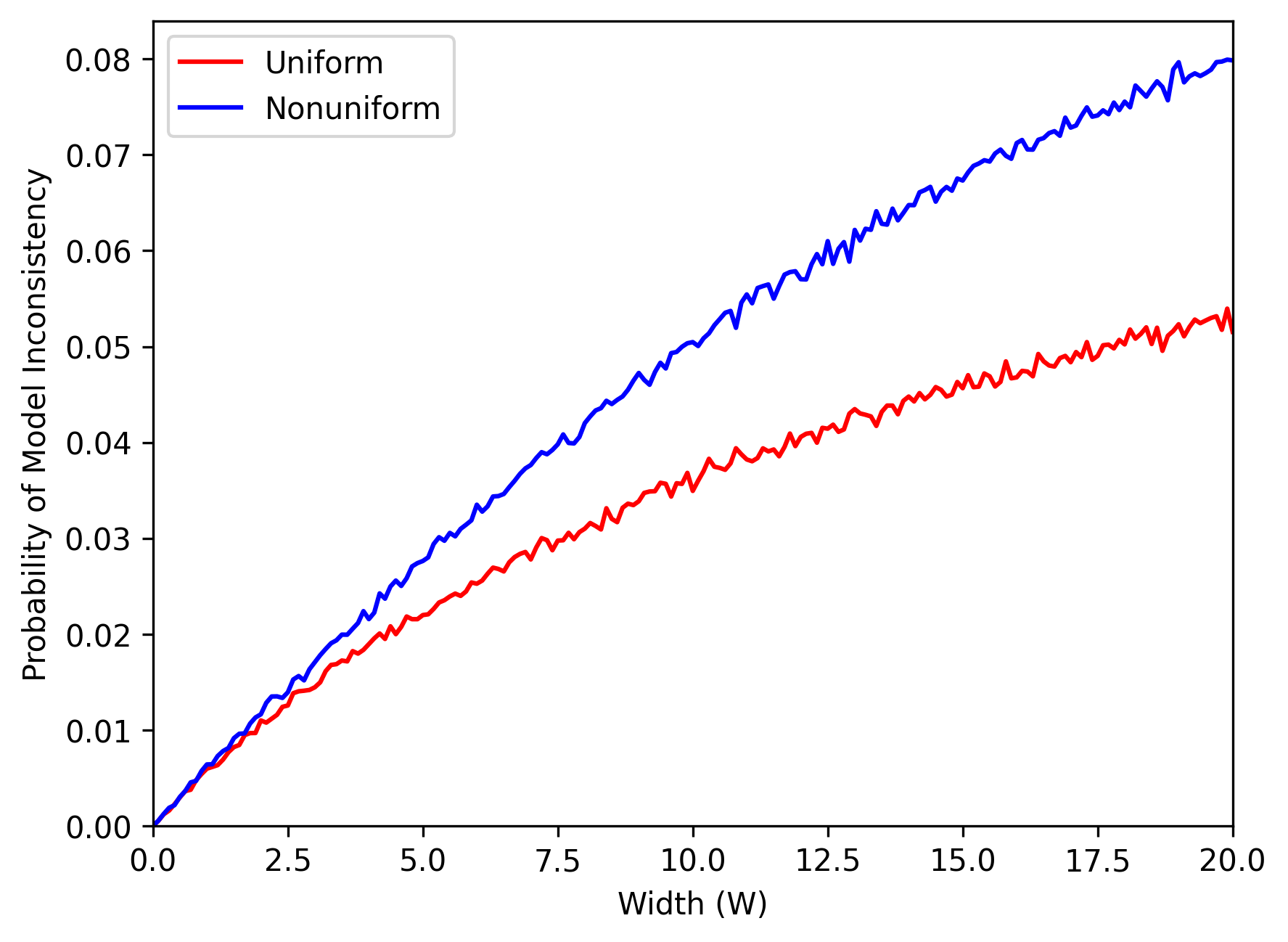}
    \caption{Probability of model inconsistency between the foundational and simplified models over 20\,000 realizations as a function of width \( w \), with \( s=20 \). The blue curve shows the probability when \( B \), \( L \), and \( D \) are sampled using the non-uniform center-width scheme, while the red curve shows the probability when \( B \), \( L \), and \( D \) are uniformly sampled from \( [0, s + w] \). In both cases, \(r_1\) and \(r_2\) are sampled using the non-uniform center-width distribution.}
    \label{fig:prob_inconsistency,Fig1}
\end{figure}

\subsection{PDF of $Z={BL}/{D}$ for $B$, $L$, and $D$ Sampled Uniformly}\label{sec:pdf_bld_unif}
When $B$, $L$, and $D$ are sampled independently from a uniform distribution over $[0,s+w]$, the PDF of the product $BL$ is given as
\begin{equation}
f_{BL}(z) = \int_{\frac{z}{s + w}}^{s + w} \frac{1}{s + w} \, \frac{1}{s + w} \frac{1}{x} \, dx
    = \frac{1}{(s + w)^2} \ln\left( \frac{(s+w)^2}{z} \right), \quad 0<z<(s+w)^2.
\end{equation}\label{eq:BLuniform}
The PDF of the reciprocal distribution $1/D$ is given as
\begin{equation}
f_{1/D}(z) = \frac{1}{(s + w) z^2}, \quad \text{for } z \in \left( \frac{1}{s + w}, +\infty \right).\label{eq:1/Dunifrom}
\end{equation}
Combining these two distributions yields the closed-form PDF for $Z={BL}/{D}$ as
\begin{equation}
f_Z(z) = \int_{0}^{\min\left((s+w)^2,\; z(s+w)\right)} \frac{1}{(s + w)^2} \ln\left( \frac{(s + w)^2}{x} \right) \cdot \frac{1}{(s + w)} \cdot \frac{1}{\left( \frac{z}{x} \right)^2} \cdot \frac{1}{x} \, dx,
\end{equation}
which evaluates to
\begin{equation}\label{eq:bl/d uniform nonuniform}
f_{BL/D}(z)=
\begin{cases}
\dfrac{2\ln\left (\dfrac{s+w}{z}\right )+1}{4(s+w)}, & 0<z\le s+w,\\[15pt]
\dfrac{s+w}{4z^{2}}, & z>s+w.
\end{cases}
\end{equation}
Details of the derivation of the PDF of $BL/D$ can be found in Appendix \ref{sec:PDF_unif}. With the PDF of $BL/D$, one can now compute the probability that the foundational and simplified models have differing survival/extinction outcomes.

\subsection{Probability of Model Inconsistency}
\subsubsection{\(X_2\) Survives in the Foundational Model and Goes Extinct in the Simplified Model}\label{sec:P1}

One of the discrepancies in model accuracy is associated with survival of \(X_2\) in the foundational model and extinction of \(X_2\) in the simplified model. This situation is associated with Eq. (\ref{eq:X_2siF}) which states that
\begin{equation}
r_1 < \frac{BL}{D} < \frac{r_1 + r_2}{2}.\nonumber %\label{eq:X_2siF}
\end{equation}

In Secs. \ref{sec:pdf_bld} and \ref{sec:pdf_bld_unif}, the PDFs of $c$, $r$, and $BL/D$ were described. These PDFs are respectively denoted $f_C(c)$, $f_R(r,c)$, and $f_Z(t)$. To find the probability of model inconsistency, one must integrate over possible values of $r_1$, $r_2$, $c$, and $BL/D=t$, accounting for the PDFs associated with each of the four variables. The limits of integration must be chosen so that \( r_1 < t < \frac{r_1 + r_2}{2} \) is satisfied.
Figure \eqref{fig:hatched-prob1,fig1} shows the overlapping region where both \( r_1 < t \) and \( r_2 > 2t - r_1 \) occur.

\begin{figure}[b]
\centering
\begin{tikzpicture}[scale=1.2, every node/.style={font=\small}]

  % Hatching the trapezoid
  \fill[pattern=north east lines, pattern color=blue!50]
    (0,5) -- (1,5) -- (1,1) -- (0,2) -- cycle;

  % Axes and boundaries
  \draw[thick, blue] (0,0) rectangle (5,5);

  % Vertical lines
  \foreach \x in {1}
      \draw[thick] (\x,0) -- (\x,5);

  % Diagonal line r1 = r2
  \draw[thick] (0,0) -- (5,5);

  % Diagonal line from (1,0) to (0,2)
  \draw[thick, green!60!black] (1,1) -- (0,2);

  % Intersections and dots
  \foreach \p in {(1,1),(0.5,0),(4.5,0)}
      \filldraw[black] \p circle (1pt);

  % Horizontal labels
  \node at (0.5,-0.3) {$\frac{w}{2}$};
  \node at (1,-0.3) {$t$};
  %\node at (4,-0.3) {$t$};
  \node at (4.5,-0.3) {$s+\frac{w}{2}$};
  \node at (5.3,-0.3) {$s+w$};

  % Vertical labels
  
  \node at (-0.3,5) {$s+w$};

  % r1 and r2 axis labels
  \node at (2.7,-0.6) {$r_1$};
  \node at (-0.6,2.3) {$r_2$};

\end{tikzpicture}
\caption{The hatched region represents the area where the conditions $r_1 < t$ and $2t - r_1 < r_2$ overlap (Eq. \eqref{eq:X_2siF}). This condition leads to \( X_2 \), the predator in a two-species predator-prey system, surviving in the foundational model but going extinct in the simplified model. The equation of the green line is \( r_2 = 2t - r_1 \), while the width of the square is \( s + w \).}
\label{fig:hatched-prob1,fig1}
\end{figure}
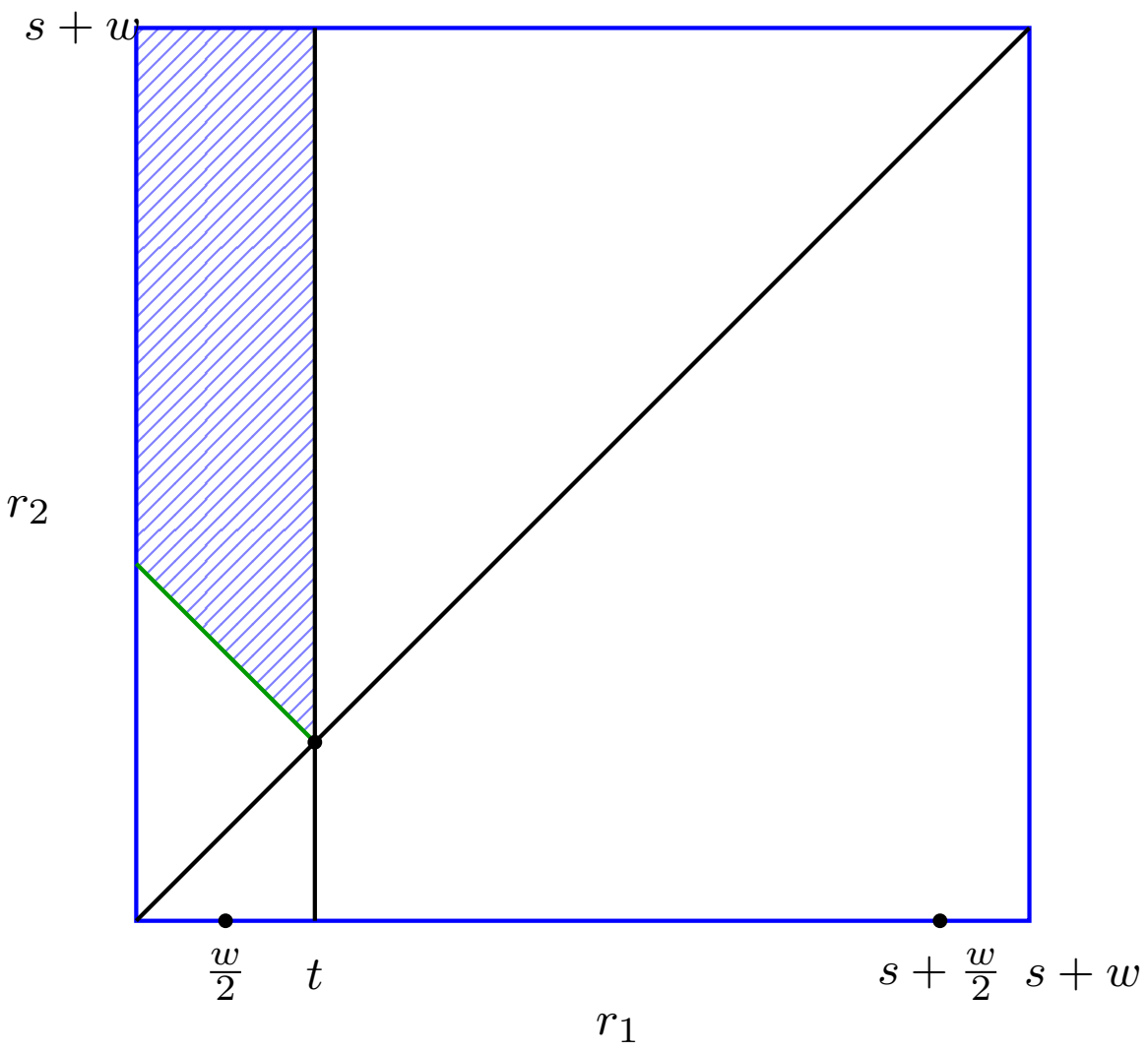

Moreover, since both \( r_1 \) and \( r_2 \) are selected randomly from the interval \([c - \frac{w}{2},\, c + \frac{w}{2}]\), the contribution to the probability integral is further restricted to the overlap between the hatched region in Fig.~\eqref{fig:hatched-prob1,fig1} and the square region of width \( w \) (centered at \( c \) in both the \( r_1 \) and \( r_2 \) directions). Figure~\eqref{fig:hatched-prob1-detail,fig2} shows this smaller region of overlap. As the center of the interval from which $r_1$ and $r_2$ are chosen changes, the small, red square moves along the diagonal of the larger, original square. This motion affects the nature of the overlapping region which contributes to the integral. 

\begin{figure}[t!]
\centering

\begin{subfigure}
\centering
\begin{tikzpicture}[scale=0.9, every node/.style={font=\small}]
  % Hatching the region
  \fill[pattern=north east lines, pattern color=blue!50]
    (1,1) -- (1,1.5) -- (0.5,1.5) -- cycle;

  % Purple square
  \draw[thick, purple] (0.5,0.5) rectangle (1.5,1.5);

  % Outer square
  \draw[thick, blue] (0,0) rectangle (5,5);

  % Vertical lines
  \foreach \x in {1}
      \draw[thick] (\x,0) -- (\x,5);

  % Diagonal line r1 = r2
  \draw[thick] (0,0) -- (5,5);

  % Green line
  \draw[thick, green!60!black] (1,1) -- (0,2);

  % Transition arrow
  \draw[->, thick, cyan] (1.5,1.5) -- (1.8,1.8);

  % Intersections and dots
  \foreach \p in {(1,1),(0.5,0),(4.5,0)}
      \filldraw[black] \p circle (1pt);

  % Horizontal labels
  %\node at (0.5,-0.3) {\tiny$\frac{w}{2}$};
  \node[black] at (0.5,-0.3) {\scriptsize$\frac{w}{2}$};
  \node at (1,-0.3) {$t$};
  %\node at (4,-0.3) {\scriptsize$t$};
  %\node at (4.5,-0.3) {\tiny$s+\frac{w}{2}$};
  %\node[blue!60!black] at (4.5,-0.3) {\tiny$s+\frac{w}{2}$};
  \node[black] at (4.3,-0.35) {\scriptsize$s+\frac{w}{2}$};
  \node at (5.3,-0.3) {\scriptsize$s+w$};

  % Vertical labels
  \node at (-0.5,5) {$s+w$};

  % Axis labels
  \node at (2.7,-0.6) {$r_1$};
  \node at (-0.6,2.3) {$r_2$};
\end{tikzpicture}
\end{subfigure}
\hfill
\hspace{0.02\textwidth}
\begin{subfigure}
\centering
\begin{tikzpicture}[scale=0.9, every node/.style={font=\small}]
  % Hatching the region
  \fill[pattern=north east lines, pattern color=blue!50]
    (1,1) -- (1,1.7) -- (0.7,1.7) -- (0.7,1.3) -- cycle;

  % Purple square
  \draw[thick, purple] (0.7,0.7) rectangle (1.7,1.7);

  % Outer square
  \draw[thick, blue] (0,0) rectangle (5,5);

  % Vertical lines
  \foreach \x in {1}
      \draw[thick] (\x,0) -- (\x,5);

  % Diagonal line r1 = r2
  \draw[thick] (0,0) -- (5,5);

  % Green line
  \draw[thick, green!60!black] (1,1) -- (0,2);

  % Intersections and dots
  \foreach \p in {(1,1),(0.5,0),(4.5,0)}
      \filldraw[black] \p circle (1pt);

  % Horizontal labels
  %\node at (0.5,-0.3) {\tiny$\frac{w}{2}$};
  \node[black] at (0.5,-0.3) {\scriptsize$\frac{w}{2}$};
  \node at (1,-0.3) {$t$};
  %\node at (4,-0.3) {$t$};
  %\node at (4.5,-0.3) {\tiny$s+\frac{w}{2}$};
  \node[black] at (4.3,-0.35) {\scriptsize$s+\frac{w}{2}$};
  \node at (5.3,-0.3) {$s+w$};

  % Vertical labels
  \node at (-0.4,5) {$s+w$};

  % Axis labels
  \node at (2.7,-0.6) {$r_1$};
  \node at (-0.3,2.3) {$r_2$};
\end{tikzpicture}
\end{subfigure}
\caption{Illustration of the blue hatched region for two values of $c$ where \( r_1 < t \) and \( 2t - r_1 < r_2 \), and where both \( r_1 \) and \( r_2 \) are selected uniformly from \( [c - \frac{w}{2},\, c + \frac{w}{2}] \). The equation of the green line is \( r_2 = 2t - r_1 \), the width of the red square is \( w \), and the width of the blue square is $s+w$. The left figure shows the blue hatched region for one choice of $c$. As $c$ changes, the red square moves along the diagonal as indicated by the cyan arrow. As it moves, the right figure shows how the blue hatched region changes.}
\label{fig:hatched-prob1-detail,fig2}
\end{figure}
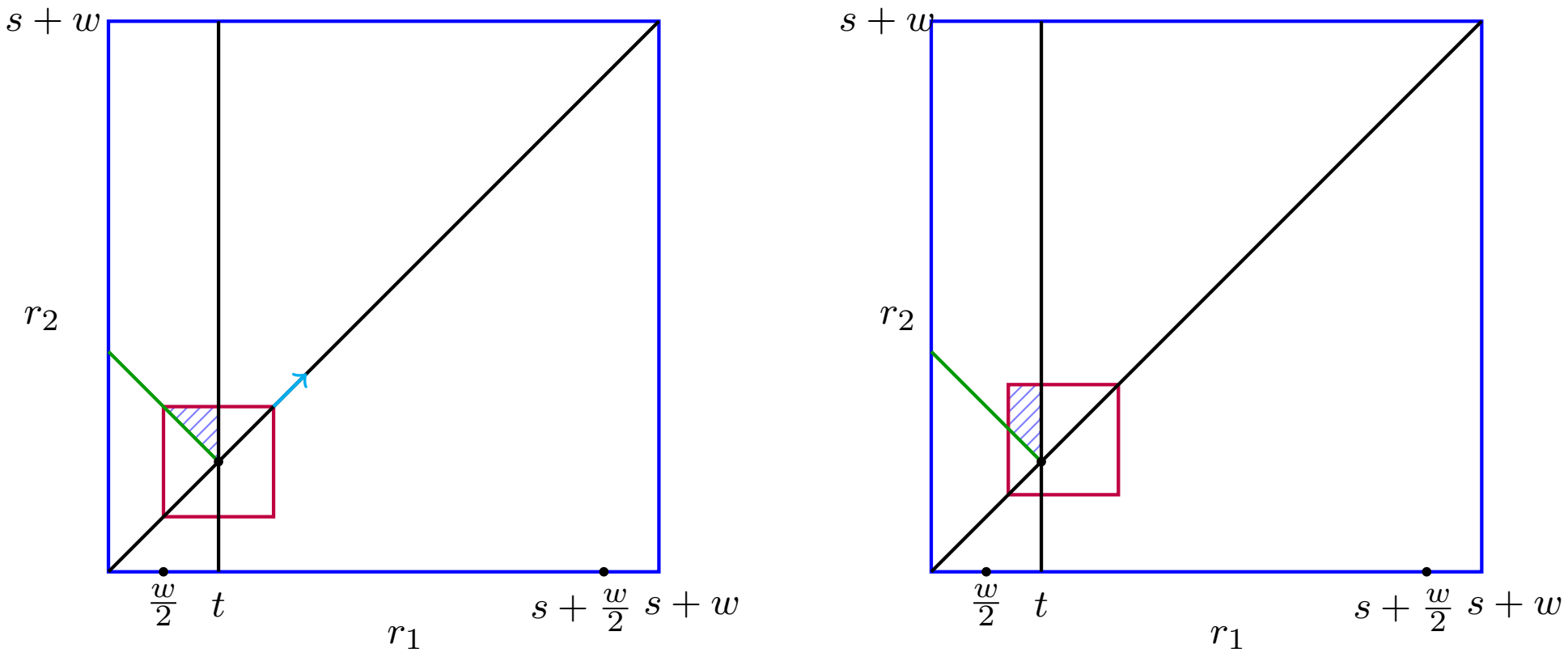

The two parts of Fig.~\eqref{fig:hatched-prob1-detail,fig2} show the overlap region for one choice of $t$ and two choices of $c$. As values are adjusted, the hatched overlapping regions will change. By integrating over the hatched region for all possible values of $c$ and $t$, the probability that $X_2$ survives in the foundational model but goes extinct in the simplified model is given by
\begin{align}
P_1(s,&w)=\nonumber\\*
&\int\limits_0^{s+w} \,\,\, \int\limits_{\frac{w}{2}}^{s+\frac{w}{2}} \,\,\,
\int\limits_{\max\left(c - \frac{w}{2}, \, 2t - \left(c + \frac{w}{2} \right)\right)}^{t} \,\,\, 
\int\limits_{2t - r_1}^{c + \frac{w}{2}} 
f_R(r_2, c) \, dr_2 \, 
f_R(r_1, c) \, dr_1 \, 
f_C(c) \, dc \, 
f_Z(t) \, dt,\label{eq:prob1condition}
\end{align}
where $f_C(c)=\frac{1}{s}$, $f_R(r,c)=\frac{1}{w}$, and $f_Z(t)$ is given by Eq. (\ref{eq:bl/d uniform nonuniform}).

Evaluating the quadruple integral given by Eq. (\ref{eq:prob1condition}) in Mathematica \citep{Mathematica} for $0<w<s$ gives
\begin{equation}
\begin{aligned}
P_1(s,w) = \frac{1}{576 s w^2 (s + w)} \biggl[
  &\; 2sw(31w^2 - 6s^2)
  - 24s(s + w)(2s^2 + 2sw + w^2)\ln 2 \\
  &+ 3(2s + w)^4 \ln(2s + w)
  - 12\bigl[(s + w)^4 - 2sw^3\bigr] \ln(s + w) \\
  &- 12s^3(3s + 4w)\ln s
  + 9w^4 \ln w
\biggr]
\end{aligned}
\label{eq:P1soln}
\end{equation}

\subsubsection{$X_2$ Survives in the Simplified Model and Goes Extinct in the Foundational Model} 
In a similar manner, one can find the probability that $X_2$ survives in the simplified model and goes extinct in the foundational model. In this scenario, Eq. (\ref{eq:X2siR}) states that
\begin{equation}
\frac{r_1 + r_2}{2} < \frac{BL}{D} < r_1 .\nonumber %\label{eq:X_2siFb}
\end{equation}
The integrand of the probability integral (Eq. (\ref{eq:prob1condition})) remains the same but the limits of integration must be adjusted so that 
 $\frac{r_1 + r_2}{2} < t <r_1 $ is satisfied. Figure \ref{fig:hatched-prob1,fig4} in Appendix \ref{sec:Appendix-prob-inconsist} shows the overlapping region where both \( r_1 > t \) and \( r_2 < 2t - r_1 \) occur. As noted in Sec. \ref{sec:P1}, since both \( r_1 \) and \( r_2 \) are selected randomly from the interval \([c - \frac{w}{2},\, c + \frac{w}{2}]\), the contribution to the probability integral is further restricted.  The two parts of Fig. \ref{fig:hatched-prob1-detail,fig5} show the overlap region for one choice of $t$ and two choices of $c$. As values are adjusted, the hatched overlapping regions will change. By integrating over the hatched region for all possible values of $c$ and $t$, the probability that $X_2$ survives in the simplified model but goes extinct in the foundational model is given by
\begin{align}
P_2(s,&w)=\nonumber\\
&\int\limits_0^{s+w} \,\,\, \int\limits_{\frac{w}{2}}^{s+\frac{w}{2}} \,\,\,
\int\limits_{t}^{\max\left(c + \frac{w}{2}, \, 2t - \left(c - \frac{w}{2} \right)\right)} \,\,\, 
\int\limits_{c - \frac{w}{2}}^{2t - r_1} 
f_R(r_2, c) \, dr_2 \, 
f_R(r_1, c) \, dr_1 \, 
f_C(c) \, dc \, 
f_Z(t) \, dt,\label{eq:prob1condition2}
\end{align}
where $f_C(c)=\frac{1}{s}$, $f_R(r,c)=\frac{1}{w}$, and $f_Z(t)$ is given by Eq. (\ref{eq:bl/d uniform nonuniform}).

\begin{figure}[t!]
    \centering
    \includegraphics[width=0.9\textwidth]{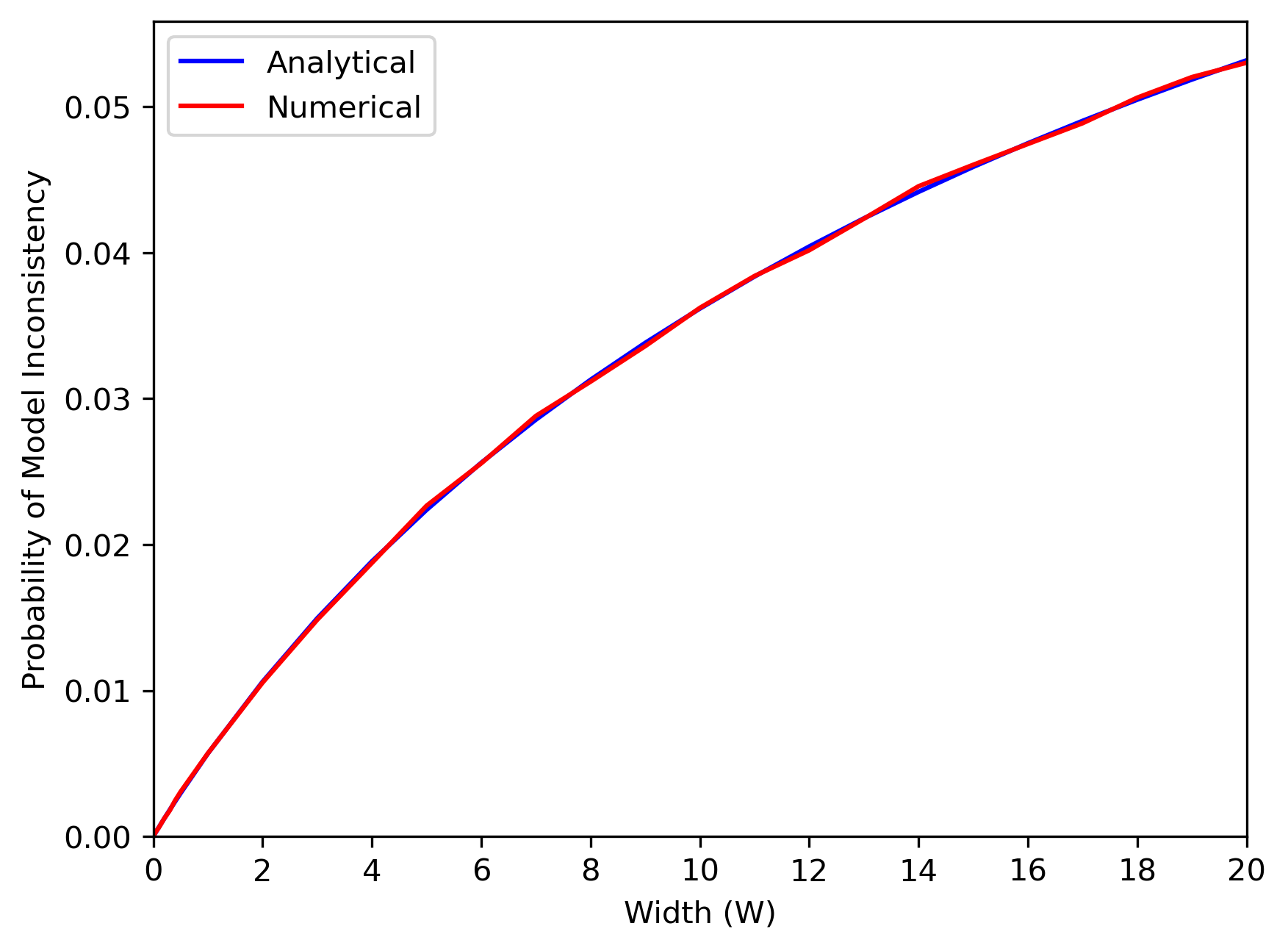}
    \caption{Probability of model inconsistency between the foundational and simplified models over 500\,000 realizations as a function of width \( w \), with \( s=20 \). The blue curve shows the analytical prediction given by $P=P_1+P_2$ (Eqs. (\ref{eq:P1soln}) and (\ref{eq:P2soln})) while the red curve shows the numerically computed probability.}
    \label{fig:prob_inconsistency_total_unif}
\end{figure}

Evaluating the quadruple integral given by Eq. (\ref{eq:prob1condition2}) for $0<w<s$ gives
\begin{equation}
\begin{aligned}
P_2(s,w) = \frac{1}{576 s w^2 (s + w)} \biggl[
  &\; 2sw(13w^2 - 18sw - 6s^2)
  + 24s(s + w)(2s^2 + 2sw + w^2)\ln 2 \\
  &- 3(2s + w)^4 \ln(2s + w)
  + 12s^4 \ln s
  + 15w^4 \ln w \\
  &+ 12(3s^4 + 8s^3w + 6s^2w^2 + 2sw^3 - w^4)\ln(s + w) \biggr ]
\end{aligned}
\label{eq:P2soln}
\end{equation}
Figure \ref{fig:prob_inconsistency_total_unif}
 shows excellent agreement, across a wide range of  $w$ values, between the analytical probability of model inconsistency given by $P=P_1+P_2$ and the numerical probability computed as the number of model inconsistencies over 500\,000 realizations.
For smaller $w$ values, the probability of inconsistency is, as expected, very small (less than 1\%). But notably, even for wide intervals with large $w$ values, the probability of inconsistency is quite small (at most 5.32\%).

\subsubsection{Properties of $P_1(s,w)$ and $P_2(s,w)$}\label{sec:P1P2props}
Equations (\ref{eq:P1soln}) and (\ref{eq:P2soln}) exhibit several properties with direct ecological interpretations. They are outlined below with details of their derivations provided in Appendix~\ref{sec:P_properties}.

\paragraph{Scale invariance ($w/s$)} Substitution of $w = \epsilon s$ into Eqs. (\ref{eq:P1soln}) and (\ref{eq:P2soln}) removes the $s$-dependence. The change of variables leads to $P_1(s,w)$ and $P_2(s,w)$ depending solely on the dimensionless ratio $\epsilon = w/s$. Ecologically, parameter averaging is governed by relative rate heterogeneity rather than absolute rate magnitudes. Therefore, different communities with the same relative spread will experience identical disagreement rates.

\paragraph{Small-heterogeneity regime ($w \ll s$)} 
The asymptotic expansion of  Eqs. (\ref{eq:P1soln}) and (\ref{eq:P2soln}) as $\epsilon = w/s \to 0^+$ gives
    \begin{align}
        P_1(s,w) &= \frac{1}{16}\left(\frac{w}{s}\right) + \frac{1}{64}\left(\frac{w}{s}\right)^2\ln\!\left(\frac{w}{s}\right) + \mathcal{O}\!\left(\frac{w^2}{s^2}\right), \\
        P_2(s,w) &= \frac{1}{16}\left(\frac{w}{s}\right) + \frac{5}{192}\left(\frac{w}{s}\right)^2\ln\!\left(\frac{w}{s}\right) + \mathcal{O}\!\left(\frac{w^2}{s^2}\right).
    \end{align}
Therefore, $P(s,w) = P_1 + P_2 = \frac{1}{8}(w/s) + \frac{1}{24}(w/s)^2\ln(w/s) + \mathcal{O}(w^2/s^2) < 1\%$ for $w/s \le 0.09$. When the predator and prey self-regulation rates are close to one another, the simplified model is unbiased to leading order. False predictions of predator extinction and predator persistence are equally likely to occur. 

\paragraph{Maximal admissible variability ($w = s$)} 
At the upper limit, when $w = s$, both probabilities collapse to constants given as
    \begin{align}
        P_1(s,s) &= \frac{50 + 243\ln 3 - 408\ln 2}{1152} \approx 2.97\%, \\
        P_2(s,s) &= \frac{-22 + 456\ln 2 - 243\ln 3}{1152} \approx 2.35\%,
    \end{align}
summing to $P(s,s) = (7 + 12\ln 2)/288 \approx 5.32\%$. Under wide rate dispersion, $P_1(s,s) > P_2(s,s)$, and the simplified model slightly  over-predicts predator extinction. This is because low $BL/D$ ratios predominate and the non-negativity of self-regulation restricts the conditions for false predictions of predator persistence.

\paragraph{Large-width saturation ($w \to \infty$)} 
By relaxing the $w \le s$ condition and letting $w/s \to \infty$ one finds the following finite saturation limits:
    \begin{align}
        \lim_{w\to\infty} P_1(s,w) &= \frac{7 - 3\ln 2}{72} \approx 6.83\%, \\
        \lim_{w\to\infty} P_2(s,w) &= \frac{1 + 3\ln 2}{72} \approx 4.28\%.
    \end{align}
The total inconsistency is thus capped at $\lim_{w\to\infty} P(s,w) = 1/9 \approx 11.11\%$. Even under arbitrarily large rate variability, the $BL/D$ constraint continues to align the two models in almost $89\%$ of communities.

\subsection{Probability of Model Inconsistency for $B$, $L$, and $D$ Sampled Non-Uniformly}\label{sec:pdf_bld_non-unif}
When $B$, $L$, and $D$ are sampled independently from the non-uniform distribution given by Eq. (\ref{piecewise_f:BL_over_D}) with $w<s$, the PDF of $BL$ is the same as that for the uniform distribution given by Eq. (\ref{eq:Bl}). However, the form of the distributions inside the integral will differ. The limits of integration are the same as in the uniform scenario, so that the PDF of $Z=BL$ is given as
\begin{equation}
    f_Z(z) = \int_{\frac{z}{(s+w)}}^{(s+w)} f_Y(y) \, f_Y\left( \frac{z}{y} \right) \frac{1}{|y|} \, dy,
    \label{eq:Bl}
\end{equation}
with $f_Y(y)$ defined by Eq. (\ref{piecewise_f:BL_over_D}).

However, because the non-uniform $f_Y$ is piecewise-defined, the integral computation is much more involved than in the case of the uniform distribution. In particular, the non-uniform $f_Y$ has three branches, with transition points at $w$, $s$ and $s+w$. The interval of integration therefore must be split wherever $y$ or $z/y$ crosses one of the transition points. The final result for the PDF of the distribution $BL$ is provided in Appendix \ref{sec:PDF_nonunif}.

Now let $Z = 1/D$. Following the same approach used for the uniform distribution (Appendix \ref{sec:1/Duniform}), the CDF is given as
\begin{equation}
F_Z(z) = P\!\left(Z \leq z \right) = P\!\left(D \ge \tfrac{1}{z}\right)
= \int_{1/z}^{s+w} f_Y(y)\,dy ,
\end{equation}
with $f_Y$ the non-uniform, trapezoidal distribution of Eq.~\eqref{piecewise_f:BL_over_D}. Because $f_Y$ is piecewise, the integral depends on which piece contains the lower limit $1/z$. The PDF of the reciprocal distribution $1/D$ is given as
\begin{equation}
f_{1/D}(z) =
\begin{cases}
\displaystyle \frac{1}{s\,w\,z^{3}}, & z \ge \dfrac{1}{w}, \\[10pt]
\displaystyle \frac{1}{s\,z^{2}}, & \dfrac{1}{s} \le z < \dfrac{1}{w}, \\[10pt]
\displaystyle \frac{(s+w) - \frac{1}{z}}{s\,w\,z^{2}}, & \dfrac{1}{s+w} < z < \dfrac{1}{s}, \\[10pt]
\displaystyle 0, & \text{otherwise.}
\end{cases}
\label{eq:1/Dnonuniform}
\end{equation}

The PDF of $BL/D$ can be found, as in the uniform case described in Section \ref{sec:BL/Dunif} by treating $BL$ and $1/D$ as independent continuous random variables with $f_{BL}$ given in Appendix \ref{sec:PDF_nonunif}, and $f_{1/D}$  given by Eq. \eqref{eq:1/Dnonuniform}. The PDF of $BL/D$ is thus
\begin{equation}
f_{BL/D}(z) = \int_{0}^{\min\left(z(s+w),\, (s+w)^2\right)} f_{BL}(x)\, f_{1/D}\!\left(\frac{z}{x}\right)\frac{1}{x}\, dx .
\label{eq:Bl/D}
\end{equation}
It is possible to integrate Eq. (\ref{eq:Bl/D}) analytically. However, because the integrand is comprised of the product of two piecewise functions with many transition points, the result is very long and complicated, and offers little insight. Therefore, we do not include the final result. Instead, we will consider specific values of $w$ and $s$, and analytically find the integral for those values.

\begin{figure}[t!]
    \centering
    \includegraphics[width=0.9\textwidth]{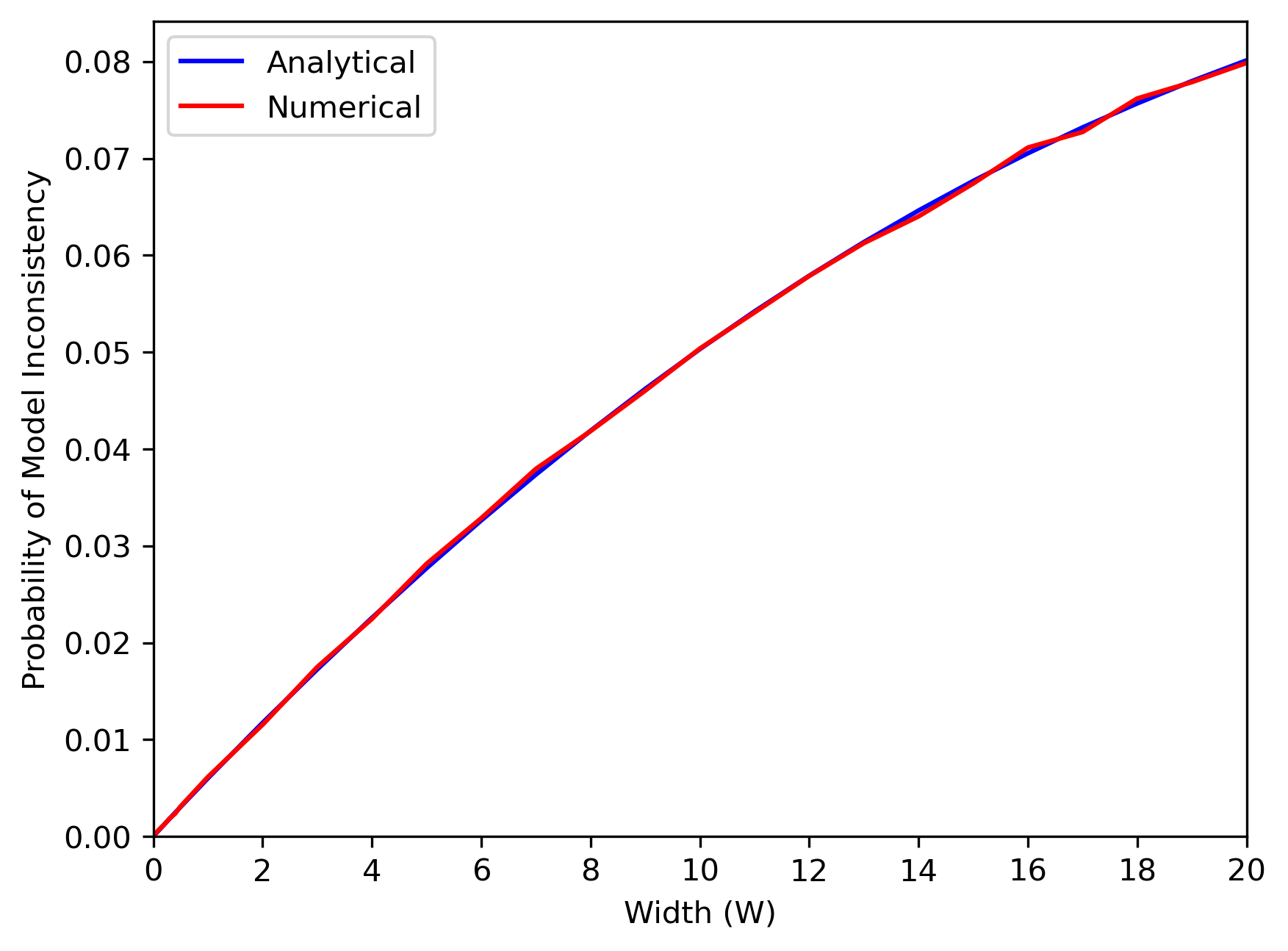}
    \caption{Probability of model inconsistency between the foundational and simplified models over 500\,000 realizations for width \( w\in[0.01, 0.05, 0.1, 0.2, \ldots, 0.5, 1, 2, 3, \ldots, 19] \), with \( s=20 \). The blue curve shows the analytical prediction given by $P=P_1+P_2$ (Eqs. (\ref{eq:prob1condition}) and (\ref{eq:prob1condition2})) while the red curve shows the numerically computed probability.}
    \label{fig:prob_inconsistency_total_nonunif}
\end{figure}

Figure \ref{fig:prob_inconsistency_total_nonunif}
 shows excellent agreement, across a wide range of  $w$ values, between the analytical probability of model inconsistency given by $P=P_1+P_2$ (Eqs. (\ref{eq:prob1condition}) and (\ref{eq:prob1condition2})) and the numerical probability computed as the number of model inconsistencies over 500\,000 realizations.
As with the uniform case, smaller $w$ values have a  probability of inconsistency less than 1\%.   Wide intervals with large $w$ values have a probability of inconsistency less than 8\%.

\section{Longer Food Chains } \label{sec:Log_Chain}
Because deriving analytical persistence probabilities becomes intractable for food chains with three or more species, we numerically solve the models. Fixing $s = 20$, we consider a selection of width values, $w \in \{0.01, 0.05, 0.1, 0.2, 0.3, 0.4, 0.5, 1, 2, 3, 4, 5, 6, 7, 8, 9, 10, 12, 14, 16, 18, 20\}$, and generate 500 realizations for each value of $w$. Each realization is integrated under both the foundational model (retaining all individual rates) and the simplified model (replacing individual rates with their averages). Accuracy for each $w$ is quantified over the 500 realizations by the mean absolute error (MAE) in extinct species counts so that
\begin{equation}
\mathrm{MAE} = \frac{1}{500} \sum_{i=1}^{500} \left|E^{(\text{foundational})}_i - E^{(\text{simplified})}_i\right|,
\end{equation}
where $E^{(\text{foundational})}_i$ and $E^{(\text{simplified})}_i$ denote the numbers of extinct species in realization $i$ for the foundational and simplified models, respectively.

The MAE is used rather than a binary, exact-match or not exact-match, metric because binary scoring can be misleading in larger communities. For example, if 9 of 10 species go extinct in the foundational model, while the simplified model predicts 8 extinctions, the binary metric will classify the comparison as a complete failure despite their close agreement. The MAE, on the other hand, better captures the overall discrepancy.

\begin{figure}[H]
    \centering

    \includegraphics[width=0.9\linewidth]{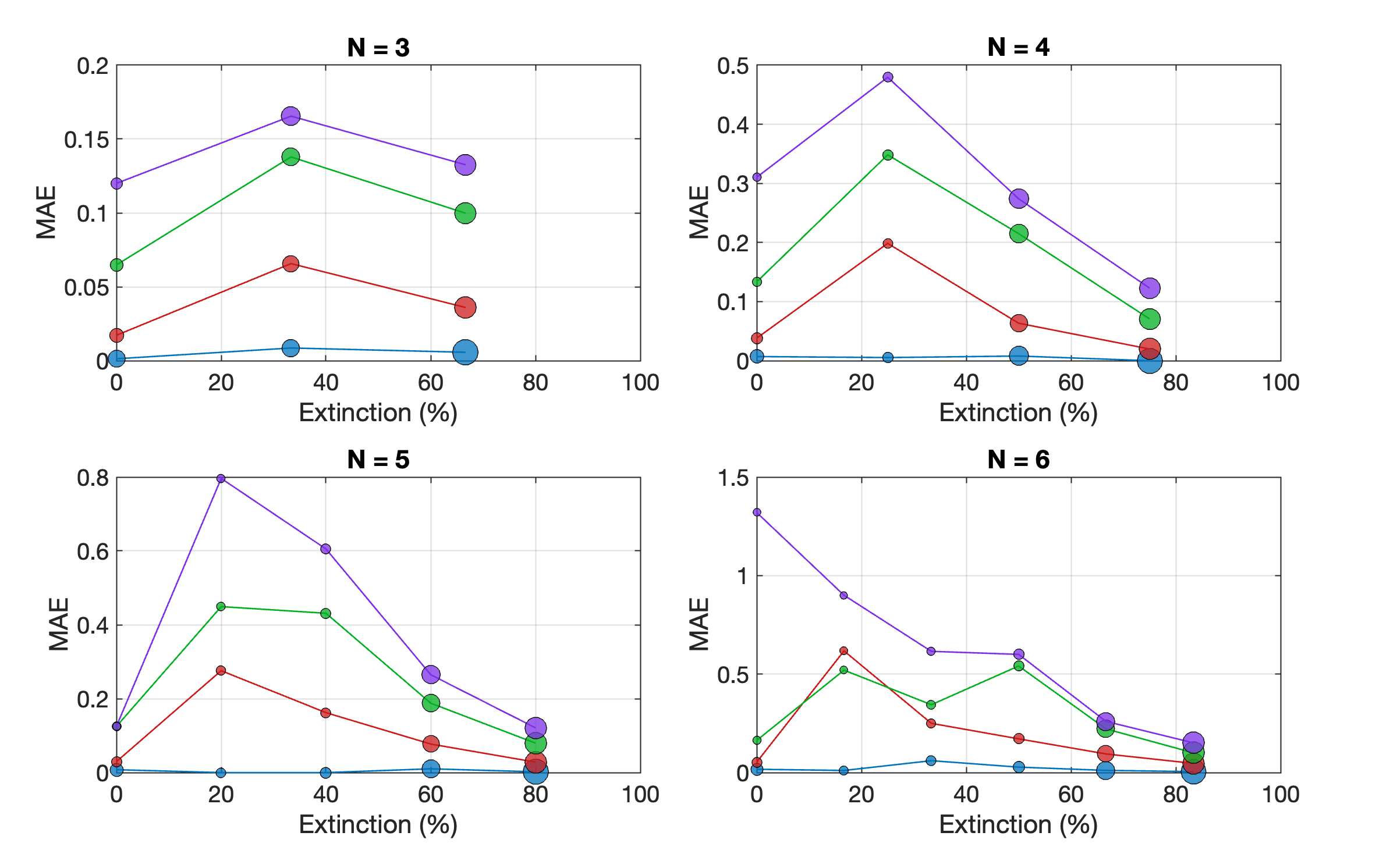}

    \vspace{0.3cm}

    \includegraphics[width=0.9\linewidth]{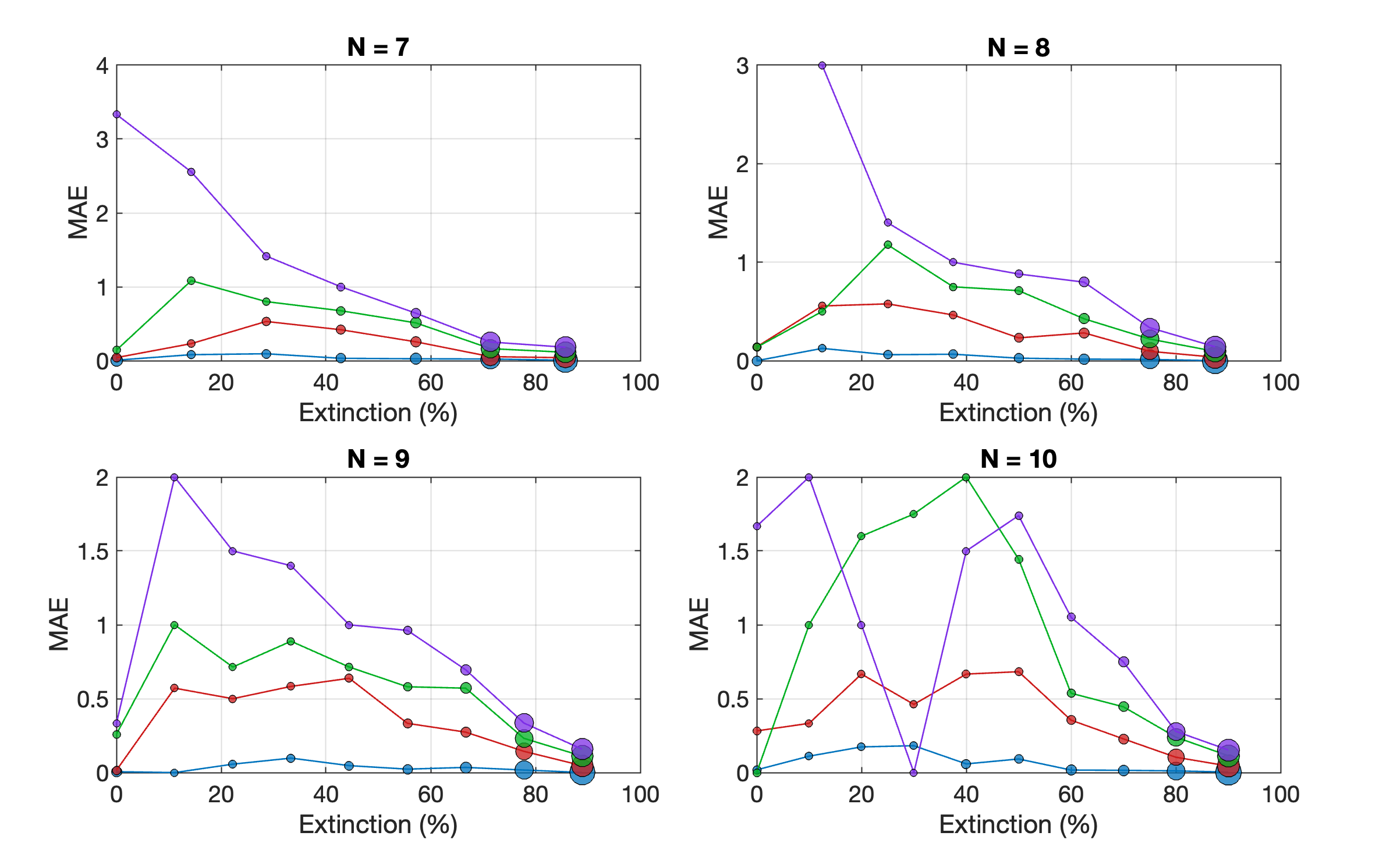}

    \caption{Mean absolute error (MAE) in the number of extinct species between the simplified and foundational models versus the  extinction percentage of the foundational model for food chains of length $n\in \{3,4,5,6,7,8,9,10\}$. Colors indicate the groupings of width w: blue corresponds to $w \in [0.01, 0.05, 0.1\text{--}0.5]$, red to $w \in [1\text{--}5]$, green to $w \in [6\text{--}10]$, and purple to $w \in [12\!:\!2\!:\!20]$. The size of the filled circles represents the relative frequency of realizations at each point, normalized within each fixed $n$ by the $11\,000$ total simulations ($500$ realizations $\times$ $22$ widths) and scaled globally across all panels using the overall minimum and maximum frequencies.}
    \label{fig:MAE_1}
\end{figure}

\begin{figure}[h!]
    \centering

    \includegraphics[width=0.9\linewidth]{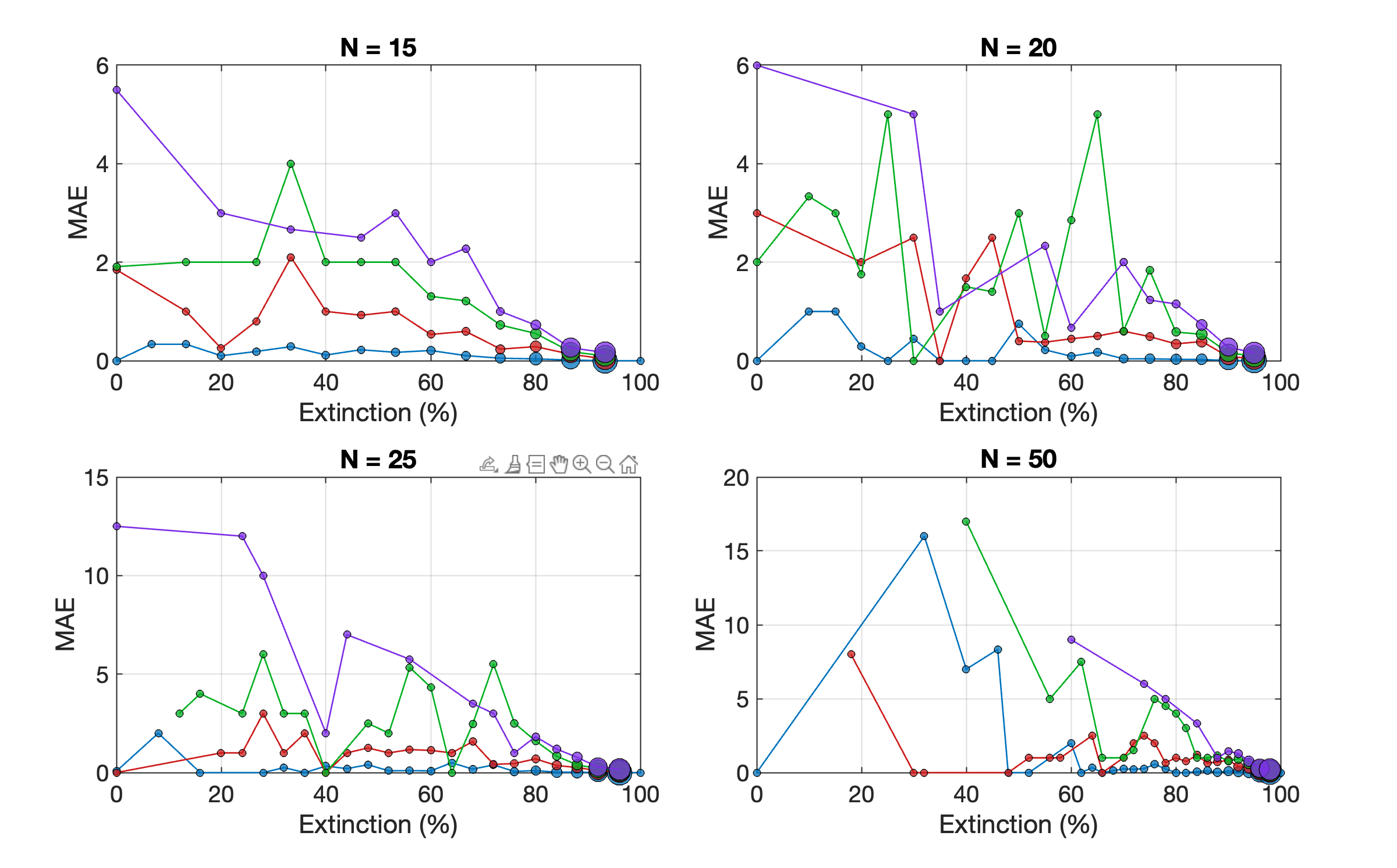}

    \vspace{0.3cm}

    \includegraphics[width=0.85\linewidth]{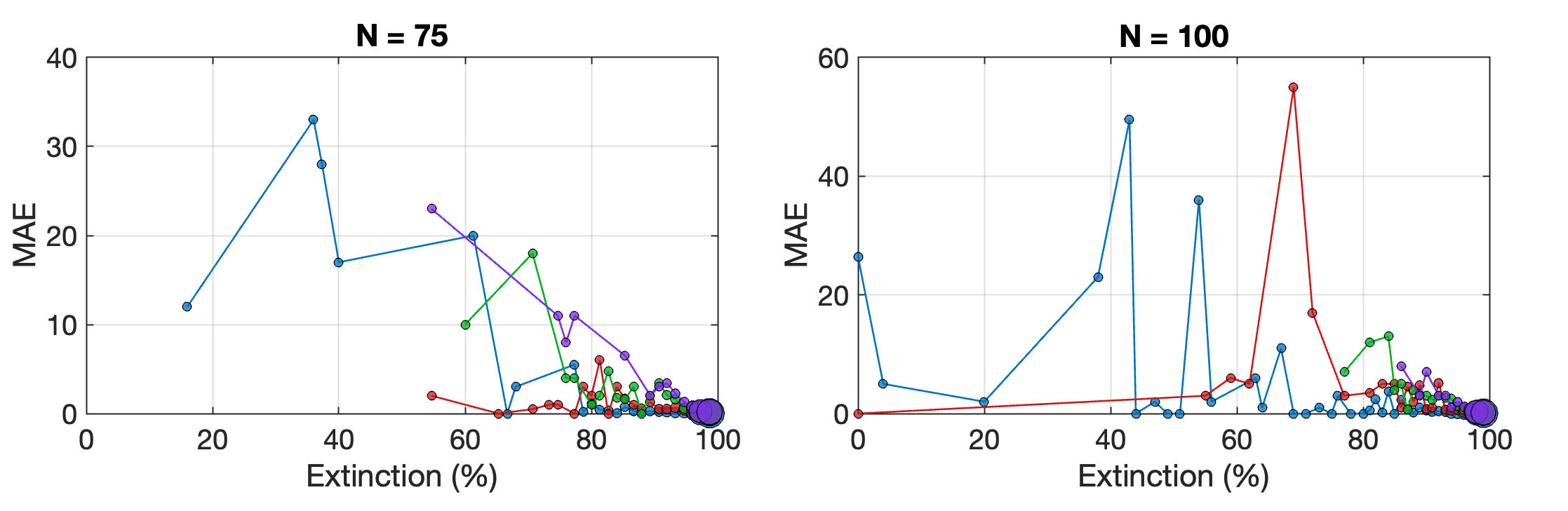}
\caption{Mean absolute error (MAE) in the number of extinct species between the simplified and foundational models versus the  extinction percentage of the foundational model for food chains of length $n\in \{15,20,25,50,75,100\}$. Colors indicate the groupings of width w: blue corresponds to $w \in [0.01, 0.05, 0.1\text{--}0.5]$, red to $w \in [1\text{--}5]$, green to $w \in [6\text{--}10]$, and purple to $w \in [12\!:\!2\!:\!20]$. The size of the filled circles represents the relative frequency of realizations at each point, normalized within each fixed $n$ by the $11\,000$ total simulations ($500$ realizations $\times$ $22$ widths) and scaled globally across all panels using the overall minimum and maximum frequencies.
}
    \label{fig:MAE_2}
\end{figure}

Figures \ref{fig:MAE_1} and \ref{fig:MAE_2} compare the performance of both models across food chain lengths with length $n \in \{3, \dots, 100\}$ by grouping $w$ into four color-coded regimes: blue  is associated with $w \in [0.01, 0.05, 0.1\text{--}0.5]$, red is associated with $w \in [1\text{--}5]$, green is associated with $w \in [6\text{--}10]$, and purple is associated with $w \in [12\!:\!2\!:\!20]$. For each $n$, the MAE is plotted against the extinction percentage for the foundational model within each width group. The extinction percentage is given as
\[
\text{Extinction Percentage} = \frac{k}{n} \times 100,
\]
where $k \in \{0, 1, \dots, n-1\}$ is the number of extinct species in a food chain of size $n$ (e.g., $0\%$, $33.3\%$, and $66.7\%$ when $n=3$). The size of the filled circles represents realization frequency, normalized within each fixed $n$ by the $11\,000$ total simulations ($500$ realizations $\times$ $22$ widths) and scaled globally across all panels using the overall minimum and maximum frequencies. There are four main trends which emerge.

First, the MAE is low at both low and high extinction percentages, peaking at intermediate extinction levels. High-extinction outcomes occur when a low basal growth rate, $B$, strong self-regulation, $r_i$, or high mortality, $d_i$, starve upper trophic levels. In this resource-limited regime, individual rate variations matter little compared to severe energy limitation, so both models predict widespread extinction and yield a low MAE.

Second, for food chains of length $n\leq 25$, the MAE generally increases with parameter width $w$ (from blue to purple). Wider sampling intervals increase the spread of individual rates around their group means, reducing how accurately the averaged simplified model represents the foundational system. For long chains with $n\geq 50$, the ordering reverses. This is because high rate variability leads to large numbers of species extinctions in both models.

Third, filled circles which are larger, cluster toward higher extinction percentages, particularly in longer food chains. As the chain length grows, the basal growth rate, $B$, becomes increasingly insufficient to sustain all of the higher trophic levels. Therefore, multi-species extinctions are more likely to occur. 

Finally, the MAE generally increases with food chain length, $n$, because larger communities introduce more independent self-regulation, interaction, and mortality rates, increasing cumulative deviations from the group averages. Consequently, while the simplified model performs well overall, particular care is warranted at intermediate extinction levels, large parameter widths $w$, and long food chains.

Table \ref{tab:w_groups1} summarizes the maximum MAE and corresponding relative error (maximum MAE divided by $n$) across all tested chain lengths and width groups. In low-heterogeneity regimes (blue and red groups), the maximum MAE remains below one species for all $n = 3\text{--}10$, with relative error dropping from at most $33\%$ at $n=3$ to $10\%$ at $n=10$. Even under high rate variability (green and purple groups), the error remains relatively small compared to the system size. For moderate values of $n=15-20$, the MAE generally stays within 2–6
species, and for larger systems, the relative error
often remains bounded and, in some cases, even decreases (e.g., 8\% for $n = 100$ in
the purple group). Overall, these results confirm that the simplified model provides an accurate, scalable approximation of full food-chain extinction dynamics.

\section{Discussion and Conclusions} \label{sec:dis,Con}
In this work, we revisit the persistence of Lotka-Volterra food chains. Different from a number of previous studies on persistence in food chains, we include self-regulation at every trophic level, rather than only on the basal species or ignoring it entirely. We replace each of the rate types with its mean, which gives a simplified model whose tridiagonal interaction matrix has a constant, averaged value along each of the three diagonals. This structure enables the combination of an $\mathbf{LU}$ factorization with the cross-ratio method to obtain an explicit, closed-form solution for the equilibrium density of every species, for food chains of arbitrary length. The analytic expressions provide persistence criteria written in terms of just a few averaged rates.

We have shown that the simplified model with averaged rates is very accurate when compared to the foundational model with individual rates when the individual rates are similar across species. For two-species chains, where the comparison can be determined exactly, averaging changes the predator's outcome (survival versus extinction) in only a small fraction of cases. In particular, the difference is less than $1\%$ for narrow rate intervals, at most $5.32\%$ for wide intervals under uniform sampling, and less than $8\%$ for wide intervals under non-uniform sampling. For longer chains, numerical simulations show that the approximation remains accurate for short-to-moderate length food chains with similar rates, but worsens as rate variability and food chain length increases. This is due to the fact that in a linear food chain, if one species goes extinct, 

\begin{table}[t!]
\centering
\caption{Maximum MAE (and corresponding relative error) for different chain lengths, $n$, and width groups. }
\label{tab:w_groups1}
\begin{tabular}{|c| c| c|c| c|}
\hline
$n$ &  $w\in[0.01, 0.05, 0.1\text{--}0.5]$&  $w\in[1\text{--}5]$ & $w\in[6\text{--}10]$ & $w\in[12\!:\!2\!:\!20]$ \\
\hline
$3$ & MAE$<$1 (33.33\%) & MAE$<$1 (33.33\%)& MAE$<$1 (33.33\%)& MAE$<$1 (33.33\%)\\
\hline
$4$ & MAE$<$1 (25\%) & MAE$<$1 (25\%)& MAE$<$1 (25\%)& MAE$<$1 (25\%)\\
\hline
$5$ & MAE$<$1 (20\%) & MAE$<$1 (20\%)& MAE$<$1 (20\%)& MAE$<$1 (20\%)\\
\hline
$6$ & MAE$<$1 (16.66\%) & MAE$<$1 (16.66\%)& MAE$<$1 (16.66\%)& MAE$<$2 (33.33\%)\\
\hline
$7$ & MAE$<$1 (14.29\%) & MAE$<$1 (14.29\%)& MAE$<$2 (28.57\%)& MAE$<$4 (57.14\%)\\
\hline
$8$ & MAE$<$1 (12.5\%) & MAE$<$1 (12.5\%)& MAE$<$2 (25\%)& MAE$\leq $3 (37.5\%)\\
\hline
$9$ & MAE$<$1 (11.11\%) & MAE$<$1 (11.11\%)& MAE$\leq$1 (11.11\%)& MAE$\leq 2$ (22.22\%)\\
\hline
${10}$ & MAE$<$1 (10\%)& MAE$<$1 (10\%)& MAE$\leq$2 (20\%)& MAE$\leq $2 (20\%)\\
\hline
${15}$ & MAE$<$1 (6.67\%) & MAE$\leq$2 (13.33\%)& MAE$\leq$4 (26.67\%)& MAE$< $6 (40\%)\\
\hline
${20}$ & MAE$<$1 (5\%) & MAE$<$4 (20\%)& MAE$\leq$5 (25\%)& MAE$< $6 (30\%)\\
\hline
${25}$ & MAE$<$2 (8\%)& MAE$<$4 (16\%)& MAE$\leq$6 (24\%)& MAE$< $13 (52\%)\\
\hline
${50}$ & MAE$<$16 (32\%) & MAE$<$8 (16\%)& MAE$\leq$16 (32\%)& MAE$< $9 (18\%)\\
\hline
${75}$ & MAE$<$32 (42.67\%) & MAE$<$8 (10.67\%)& MAE$\leq$18 (24\%)& MAE$< $22 (29.33\%)\\
\hline
${100}$ & MAE$<$49 (49\%) & MAE$<$55 (55\%)& MAE$\leq$16 (16\%)& MAE$< $8 (8\%)\\
\hline
\end{tabular}
\end{table}

\noindent then all the species above it will also eventually go extinct. Furthermore, larger errors are concentrated at intermediate extinction levels. This is because the two models will agree, regardless of the rate values, when most species persist or when a weak basal species leads to a widespread collapse of the food chain.  In very long chains ($n \ge 50$), this agreement partly reflects the difficulty a single basal species has in supporting the entire food chain. High rate variability creates nearly universal upper-trophic collapse, thus yielding low maximum errors (e.g., $8\%$ at $n = 100$). On the other hand, low variability allows for occasional long-chain survival events, alongside finite-sample variability in low-frequency extinction bins such as at $n = 7$.

It is important to note a few ecological simplifications when interpreting our analytical benchmark. First, when drawing rates from shared intervals, one is omitting the trophic or allometric gradients across trophic levels.  Second, the interaction rates, $L$ and $U$, are averaged independently instead of being coupled through the trophic conversion efficiency. However, $L/U$ effectively captures an average conversion ratio. Third, while positive equilibrium densities  guarantee global asymptotic stability as previously noted, deterministic feasibility does not account for demographic or environmental stochasticity when equilibrium abundances are positive yet very small. Despite these simplifications, the simplified model provides a valuable benchmark that improves our understanding of species persistence in food chains.

There are several interesting problems to pursue in the future. One useful path would be to derive explicit persistence thresholds, including the minimum birth-to-death ratio, $B/D$, required as food chain length increases as $n\to\infty$. Additionally, the derivation of an analytical probability of model inconsistency for chains of three or more species would be very useful. Lastly, one could extend our approach to more complex food webs by adding branches one at a time to the basal species or to other species in the food chain. By averaging rates across each new branching structure, the interaction matrix will become more complicated, but solutions can possibly be found using block-$\mathbf{LU}$ decompositions or Schur-complement reductions.

\clearpage

\begin{appendices}
\section{Decomposition of Tridiagonal Matrices}\label{sec:Appen}
Consider the $n\times n$ tridiagonal matrix $\mathbf{A}$ given by
\begin{equation}
\mathbf{A} =
\begin{bNiceMatrix}[columns-width=auto]
b_1 & c_1 & 0 & 0 & \dots & 0 \\
a_2 & b_2 & c_2 & 0 & \dots & 0 \\
0 & a_3 & b_3 & c_3 & \dots & 0 \\
\vdots & \vdots & \ddots & \ddots & \ddots & \vdots \\
0 & \dots & 0 & a_{n-1} & b_{n-1} & c_{n-1} \\
0 & \dots & 0 & 0 & a_{n} & b_{n} 
\end{bNiceMatrix}. 
\label{eq:Apptridiagonal}
\end{equation}
Let $k$ denote the $k\times k$ submatrix, $A_k$ of  $\mathbf{A}$ for $k = 1, 2, \ldots, n$, and define the  sequence
\begin{equation}
\delta_0 = 1, \quad
\delta_1 = b_1, \quad
\delta_k = b_k \delta_{k-1} - a_k c_{k-1} \delta_{k-2}, \quad 2 \le k \le n. \label{eq:deltarecurrence}
\end{equation}
Then one can show by induction that the determinant of $\mathbf{A}_k$ is equal to $\delta_k$.
If $\delta_k \neq 0$, for $k = 1, \ldots, n$,
then $\mathbf{A}$ can be decomposed as $\mathbf{A}=\mathbf{LU}$ where the lower triangular matrix $\mathbf{L}$ and the upper triangular matrix $\mathbf{U}$ are given by
\begin{equation}
\mathbf{L}=\begin{bNiceMatrix}[columns-width=auto]
    1&0&0&0&\dots&0\\
a_2\frac{\delta_0}{\delta_1}&1&0&0&\dots&0\\
    0&a_3\frac{\delta_1}{\delta_2}&1&0&\dots&0\\
    \vdots&\vdots&{\rotatebox{70}{$\vdots$}}&{\rotatebox{67}{$\vdots$}}&\vdots&\vdots\\
    0&\dots&0&a_{n-1}\frac{\delta_{n-3}}{\delta_{n-2}}&1&0\\
    0&\dots&0&0&a_n\frac{\delta_{n-2}}{\delta_{n-1}}&1
\end{bNiceMatrix},
\end{equation}
and
\begin{equation}
\mathbf{U}=\begin{bNiceMatrix}[columns-width=auto]
        \frac{\delta_1}{\delta_0}&c_1&0&0&\dots&0\\
    0&\frac{\delta_2}{\delta_1}&c_2&0&\dots&0\\
    0&0&\frac{\delta_3}{\delta_2}&c_3&\dots&0\\
    \vdots&\vdots&\vdots&\ddots&\ddots&\vdots\\
    0&\dots&0&0&\frac{\delta_{n-1}}{\delta_{n-2}}&c_{n-1}\\
    0&\dots&0&0&0&\frac{\delta_n}{\delta_{n-1}}
\end{bNiceMatrix}.\label{eq:AppA}
\end{equation}
Defining $\widetilde{d}_k=\delta_k/\delta_{k-1}$ allows one to rewrite the $\mathbf{A}=\mathbf{LU}$ decomposition using the simplified matrices
\begin{equation}
\mathbf{L}=\begin{bNiceMatrix}[columns-width=auto]
    1&0&0&0&\dots&0\\
    a_2/\widetilde{d}_1&1&0&0&\dots&0\\
    0&a_3/\widetilde{d}_2&1&0&\dots&0\\
    \vdots&\vdots&{\rotatebox{70}{$\vdots$}}&{\rotatebox{67}{$\vdots$}}&\vdots&\vdots\\
    0&\dots&0&a_{n-1}/\widetilde{d}_{n-2}&1&0\\
    0&\dots&0&0&a_{n}/\widetilde{d}_{n-1}&1
\end{bNiceMatrix}\label{eq:AppL}
\end{equation}
and
\begin{equation}
\mathbf{U}=\begin{bNiceMatrix}[columns-width=auto]
    \widetilde{d}_1&c_1&0&0&\dots&0\\
    0&\widetilde{d}_2&c_2&0&\dots&0\\
    0&0&\widetilde{d}_3&c_3&\dots&0\\
    \vdots&\vdots&\vdots&\ddots&\ddots&\vdots\\
    0&\dots&0&0&\widetilde{d}_{n-1}&c_{n-1}\\
    0&\dots&0&0&0&\widetilde{d}_n
\end{bNiceMatrix}.\label{eq:AppU}
\end{equation}
By multiplying $\mathbf{L}$ and $\mathbf{U}$
using Eqs.~\eqref{eq:AppL} and \eqref{eq:AppU} and equating the result with matrix $\mathbf{A}$ given by Eq.~\eqref{eq:Apptridiagonal}, one can obtain a recursive equation for $\widetilde{d}_k$ given as
\begin{equation}
    \widetilde{d}_{k+1} = b_{k+1} - \frac{a_{k+1}c_{k}}{\widetilde{d}_k}, \, \text{for} \, k = 1, \ldots, n-1, \, \text{with} \, \widetilde{d}_{1} = b_{1}.
    \label{eq:recursiveapp}
\end{equation}

\section{Solving the Recursive Equation for $\widetilde{d}_k$}\label{sec:AppenB}
The recursive equation given by Eq. \eqref{eq:recursive} can be rewritten as
\begin{equation}
    \widetilde{d}_{k+1}=\frac{-R\widetilde{d}_k+LU}{\widetilde{d}_k}.
    \label{eq:rec-rewrite}
\end{equation}
This equation is a discrete dynamical system governed by a linear fractional, or M\"{o}bius, transformation, which has the general form
\begin{equation}
    \widetilde{d}_{k+1}=\frac{a\widetilde{d}_k+b}{c\widetilde{d}_k+d}.
\end{equation}

To solve Eq. \eqref{eq:rec-rewrite}, one must first find the fixed points, $d^*$, which satisfy
\begin{equation}
    d^*=\frac{-Rd^*+LU}{d^*}.
\end{equation}
Using the quadratic formula, the fixed points are found to be
\begin{equation}
    \alpha=\frac{-R+\sqrt{R^2+4LU}}{2} \quad {\rm and} \quad \beta=\frac{-R-\sqrt{R^2+4LU}}{2}.
\end{equation}

For any linear fractional map, the cross-ratio evolves geometrically as
\begin{equation}
    \frac{\widetilde{d}_k - \alpha}{\widetilde{d}_k - \beta} = q \cdot \frac{\widetilde{d}_{k-1}-\alpha}{\widetilde{d}_{k-1}-\beta},
\end{equation}
where $q = \frac{-R - \alpha}{-R - \beta} = \frac{\beta}{\alpha}$. Iterating from $\widetilde{d}_1 = -R$, one can show that
\begin{equation}
    \widetilde{d}_1 - \alpha = \beta \quad {\rm and} \quad \widetilde{d}_1 - \beta = \alpha,
\end{equation}
so that
\begin{equation}
\frac{\widetilde{d}_1 - \alpha}{\widetilde{d}_1 - \beta} = \frac{\beta}{\alpha}. 
\end{equation}
Therefore,
\begin{equation}
    \frac{\widetilde{d}_k - \alpha}{\widetilde{d}_k - \beta} = \left(\frac{\beta}{\alpha}\right)^k.\label{eq:cre}
\end{equation}
  
Solving the cross-ratio equation given by Eq. \eqref{eq:cre} leads to the closed-form solution of the recursive equation given by Eq. \eqref{eq:recursive}:
\begin{equation}
    \widetilde{d}_k = \frac{\alpha^{k+1} - \beta^{k+1}}{\alpha^k - \beta^k}.
\end{equation}

\section{Derivation of Basal Coexistence as a Function of Chain Length}\label{sec:app-basal}
Below are the detailed derivations for the result of Proposition 1 and the three properties of Sec. \ref{sec:basal-length}.

\subsection{Proof of Proposition 1}
Let $R, L, U, B, D > 0$, and let $\alpha, \beta$ be as given in Eq. (\ref{eq:alpha_beta}). Set $\Delta = \sqrt{R^2 + 4LU} = \alpha - \beta > 0$ and $\mu = -\beta = (R + \Delta)/2 > 0$.

\paragraph{Closed-form expression and recurrence for the leading principal minors}
Let $\delta_m = \det A_m$ denote the leading $m \times m$ minor of the interaction matrix $A$ for the simplified model, with $\delta_0 = 1$. Using the fact that $\tilde{d}_k = \delta_k / \delta_{k-1}$ (Appendix \ref{sec:Appen}), the product of the first $m$ pivots of $\mathbf{U}$ telescopes to
\begin{equation}
\delta_m = \prod_{j=1}^{m} \tilde{d}_j = \prod_{j=1}^{m} \frac{\alpha^{j+1} - \beta^{j+1}}{\alpha^j - \beta^j} = \frac{\alpha^{m+1} - \beta^{m+1}}{\alpha - \beta} = \frac{\alpha^{m+1} - \beta^{m+1}}{\Delta},\label{eq:deltamC}
\end{equation}
where we have substituted the cross-ratio solution of $\tilde{d}_k$ (Eq. (\ref{eq:dktildeq}) and Appendix \ref{sec:AppenB}). 

Since $\alpha + \beta = -R < 0$ and $\alpha\beta = -LU < 0$, then $\alpha > 0 > \beta$ and $\mu = -\beta > \alpha > 0$. Writing $\beta = -\mu$ allows one to write Eq. (\ref{eq:deltamC}) as
\begin{equation}
\delta_m = \frac{\alpha^{m+1} - (-\mu)^{m+1}}{\Delta} = (-1)^m \frac{\mu^{m+1} + (-1)^m \alpha^{m+1}}{\Delta}.
\end{equation}
Because $\mu > \alpha > 0$ and $\Delta > 0$, then $\mu^{m+1} + (-1)^m \alpha^{m+1} \ge \mu^{m+1} - \alpha^{m+1} > 0$ for all $m \ge 0$. Thus the $\operatorname{sign}(\delta_m) = (-1)^m$. And therefore, every $\tilde{d}_k = \delta_k/\delta_{k-1} <0$ with
\begin{equation}
|\delta_m| = \frac{\mu^{m+1} + (-1)^m \alpha^{m+1}}{\Delta}.
\end{equation}
Furthermore, if one uses the simplified model's average parameters so that $a_k = L$, $b_k = -R$, and $c_{k-1} = -U$, then Eq. (\ref{eq:deltarecurrence}) gives $\delta_m = -R\delta_{m-1} + LU\delta_{m-2}$ for $m \ge 2$ with $\delta_0 = 1$ and $\delta_1 = -R$. Substituting $\delta_m = (-1)^m |\delta_m|$ and multiplying by $(-1)^m$ gives the recurrence
\begin{equation}
|\delta_m| = R|\delta_{m-1}| + LU|\delta_{m-2}| \quad (m \ge 2), \qquad |\delta_0| = 1, \quad |\delta_1| = R.
\end{equation}

\paragraph{Evaluation of the coexistence threshold $\theta_n$}
We evaluate the forward-substitution solution given by Eq. (\ref{eq:rho_k}) with $k = n$ and use the telescoping product $P_j^{n-1} = \prod_{l=j}^{n-1} \tilde{d}_l = \delta_{n-1}/\delta_{j-1}$, with $P_n^{n-1} = 1$. The result is
\begin{equation}
\rho_n = D \sum_{i=0}^{n-2} (-1)^i \frac{L^i}{P_{n-i}^{n-1}} + (-1)^n \frac{L^{n-1}}{P_1^{n-1}} B
= D \sum_{i=0}^{n-2} (-1)^i L^i \frac{\delta_{n-i-1}}{\delta_{n-1}} + (-1)^n \frac{L^{n-1}}{\delta_{n-1}} B.
\end{equation}
Since $\delta_k = (-1)^k |\delta_k|$, we have $(-1)^i \delta_{n-i-1}/\delta_{n-1} = |\delta_{n-i-1}|/|\delta_{n-1}| > 0$ and $(-1)^n / \delta_{n-1} = -1/|\delta_{n-1}|$. Changing the summation index to $m = n - 1 - i$ gives
\begin{equation}
\rho_n = \frac{1}{|\delta_{n-1}|} \left[ D \sum_{m=1}^{n-1} L^{n-1-m} |\delta_m| - B L^{n-1} \right].\label{eq:rho_nC}
\end{equation}
The back-substitution solution in Eq. (\ref{eq:Xn}) gives $X_n = \rho_n / \tilde{d}_n$. Substitution of $\rho_n$ from Eq. (\ref{eq:rho_nC}) and $\tilde{d}_n = \delta_n / \delta_{n-1} = -|\delta_n| / |\delta_{n-1}|$ into Eq. (\ref{eq:Xn}) gives
\begin{equation}
X_n = \frac{\rho_n}{\tilde{d}_n} = \frac{1}{|\delta_n|} \left[ B L^{n-1} - D \sum_{m=1}^{n-1} L^{n-1-m} |\delta_m| \right].
\end{equation}
Because $|\delta_n| > 0$, $L > 0$, and $D > 0$, it follows that
\begin{equation}
X_n > 0 \iff B L^{n-1} > D \sum_{m=1}^{n-1} L^{n-1-m} |\delta_m| \iff \frac{B}{D} > \sum_{m=1}^{n-1} \frac{|\delta_m|}{L^m} =: \theta_n.\label{eq:theta_nC}
\end{equation}
In Section \ref{sec:basal-length} it was shown by Eq. (\ref{eq:reduce_Xn}) that
\begin{equation*}
X_k > 0, \,\, k = 1, \ldots, n \iff X_n > 0. 
\end{equation*}
Combining this with the equivalence of Eq. (\ref{eq:theta_nC}) proves that all $n$ species coexist if and only if $B/D > \theta_n$.

\subsection{Property Results}

\paragraph{Small food chain lengths and vanishing self-regulation} When $n = 2$, $\theta_2 = |\delta_1|/L = R/L$, so that $B/D > R/L$ (or equivalently $BL/D > R$) is the two-species  persistence condition. When $n = 3$, $\theta_3 =|\delta_1|/L + |\delta_2|/L^2$. Since $|\delta_2| = R|\delta_1| + LU|\delta_0| = R^2 + LU$, $\theta_3 = R/L + (R^2 + LU)/L^2$. Because $|\delta_m| > 0$ for all $m \ge 1$, every chain with $n \ge 3$ satisfies $\theta_n \ge \theta_3 > U/L$. Therefore, $\lim_{R \to 0^+} \theta_n \ge U/L > 0$ for all $n \ge 3$.

\paragraph{Monotonicity and marginal trophic cost} Since $\theta_{n+1} - \theta_n = |\delta_n|/L^n > 0$, $\theta_n$ is strictly increasing in $n$. Therefore, coexistence of a food chain with $n$ species implies coexistence of any shorter food chain of $n - 1$ species. Dividing the recurrence for $|\delta_m|$ by $L^m$ gives $|\delta_m|/L^m = (R/L)(|\delta_{m-1}|/L^{m-1}) + (U/L)(|\delta_{m-2}|/L^{m-2})$ with $|\delta_0| = 1$ and $|\delta_1|/L = R/L$. Each term, and thus $\theta_n$, depends only on $(R, L, U)$ via the dimensionless ratios $R/L$ and $U/L$.

\paragraph{Asymptotic behavior of long food chains} By substituting $|\delta_m| = (\mu^{m+1} + (-1)^m \alpha^{m+1})/\Delta$ into $\theta_n$, one can  split $\theta_n$ into two finite geometric series with ratios $q_1 = \mu/L > 0$ and $q_2 = -\alpha/L < 0$ so that
\begin{equation}
\theta_n = \frac{\mu}{\Delta} \sum_{m=1}^{n-1} q_1^m + \frac{\alpha}{\Delta} \sum_{m=1}^{n-1} q_2^m
= \frac{1}{\Delta} \left[ \mu \frac{q_1(q_1^{n-1} - 1)}{q_1 - 1} + \alpha \frac{q_2(q_2^{n-1} - 1)}{q_2 - 1} \right] \qquad (q_1 \ne 1).\label{eq:split}
\end{equation}
Since $\beta = -\mu$ is a root of $\beta^2 + R\beta - LU = 0$ (Appendix~B), $\mu > 0$ is the unique positive root of $g(x) := x^2 - Rx - LU = 0$. Because $g(0) = -LU < 0$ and $g$ opens upward, then $g(x) < 0$ for $0 < x < \mu$ and $g(x) > 0$ for $x > \mu$. Evaluating $g$ at $x = L > 0$ gives $g(L) = L(L - R - U)$, so that
\begin{equation}
\mu > L \iff g(L) < 0 \iff L < R + U.
\end{equation}
Similarly,
\begin{equation}
\mu = L \iff L = R + U,
\end{equation}
and
\begin{equation}
\mu < L \iff L > R + U,
\end{equation}
while $|q_2| = \alpha/L < \mu/L = q_1$ always holds.

When $L < R + U$, one has $q_1 > 1$ and $|q_2| < q_1$, so the first geometric series in Eq. (\ref{eq:split}) dominates as $n \to \infty$. Therefore,
\begin{equation}
\theta_n \simeq \frac{\mu q_1^n}{\Delta(q_1 - 1)} = \frac{\mu L}{\Delta(\mu - L)}\left(\frac{\mu}{L}\right)^n,
\end{equation}
exhibits geometric growth. Setting $\theta_n = B/D$ and solving for $n$ yields $n_{\max} \simeq \ln[(B/D)\Delta(\mu - L)/(\mu L)] / \ln(\mu/L)$.

When $L = R + U$, one has $\mu = L$ ($q_1 = 1$), and $\alpha = U$ ($|q_2| = U/L < 1$), and $\Delta = \mu + \alpha = R + 2U$. The first sum in Eq. (\ref{eq:split}) equals $\frac{L}{\Delta}(n - 1)$ while the second geometric series converges. Therefore
\begin{equation}
\theta_n = \frac{L}{R + 2U}(n - 1) \simeq \frac{L}{R + 2U} n,
\end{equation}
exhibits linear growth.

When $L > R + U$, one has $|q_2| < q_1 < 1$, so both geometric series in Eq. (\ref{eq:split}) converge as $n \to \infty$. Therefore,
\begin{equation}
\theta_\infty = \lim_{n \to \infty} \theta_n = \frac{1}{\Delta} \left[ \frac{\mu^2}{L - \mu} - \frac{\alpha^2}{L + \alpha} \right]
= \frac{L(\mu^2 - \alpha^2) + \alpha\mu(\mu + \alpha)}{\Delta [L^2 - L(\mu - \alpha) - \alpha\mu]}.\label{eq:theta_inf}
\end{equation}
With $\mu + \alpha = \Delta$, $\mu - \alpha = R$, and $\alpha\mu = LU$, Eq. (\ref{eq:theta_inf}) simplifies to the saturation constant
\begin{equation}
\theta_\infty = \frac{\Delta L(R + U)}{\Delta L(L - R - U)} = \frac{R + U}{L - R - U}.
\end{equation}

\section{Derivation of the PDF of $Z=BL/D$ for $B$, $L$, and $D$ Sampled Uniformly}\label{sec:PDF_unif}
Let $B$, $L$, and $D$ be independent and uniformly distributed on $[0, s+w]$. Then $B$, $L$, and $D$ each have a PDF given by $\frac{1}{s+w}$.

\subsection{PDF of ${BL}$}
Let $Z = XY$. For independent and continuous $X$ and $Y$ with densities given respectively by $f_X$ and $f_Y$, the PDF of the product is
\begin{equation}
    f_Z(z) = \int_{-\infty}^{\infty} f_X(x)\, f_Y\!\left(\frac{z}{x}\right) \frac{1}{|x|}\, dx.
    \label{eq:Bl}
\end{equation}

Now let $X = B$ and $Y = L$, which are independent and uniform on $[0, s+w]$, so
\[
f_X(x) = f_Y(x) = \frac{1}{s+w} \quad \text{for } 0 \le x \le s+w, \quad \text{and } 0 \text{ otherwise.}
\]
The integrand of Eq. \eqref{eq:Bl} is nonzero only when both $f_X(x) > 0$ and $f_Y(z/x) > 0$, so that
\[
0 < x \le s+w \qquad \text{and} \qquad 0 < \frac{z}{x} \le s+w.
\]
The first condition is the support of $B$ and gives the upper limit $x \le s+w$. Since $z > 0$ and $x > 0$, the inequality $z/x > 0$ holds automatically. The inequality $z/x \le s+w$ is the support of $L$. Multiplying by $x > 0$ and dividing by $s+w$ gives $x \ge \frac{z}{s+w}$, the lower limit. Because $x > 0$, the absolute value becomes $|x| = x$. The two conditions are compatible only when $\frac{z}{s+w} < s+w$, so that $z < (s+w)^2$, which is the support of $Z$. Hence
\begin{equation}
f_Z(z) = \int_{\frac{z}{s+w}}^{s+w} \frac{1}{s+w}\,\frac{1}{s+w}\,\frac{1}{x}\,dx
= \frac{1}{(s+w)^2}\ln\!\left(\frac{(s+w)^2}{z}\right),
\qquad 0 < z < (s+w)^2,
\label{eq:BLuniform}
\end{equation}
and $f_Z(z) = 0$ otherwise.

\subsection{PDF of ${1/D}$}\label{sec:1/Duniform}
Let $Z = 1/D$. Since $0 < D < s+w$, we have $Z > \frac{1}{s+w}$, and $Z \to \infty$ as $D \to 0^{+}$, so the support is $\left(\frac{1}{s+w}, \infty\right)$. The CDF is
\begin{equation}
F_Z(z) = P\!\left(Z \leq z \right) = P\!\left(D \ge \tfrac{1}{z}\right)
= \int_{1/z}^{s+w} \frac{1}{s+w}\,dD
= 1 - \frac{1}{z(s+w)},
\end{equation}
and differentiating gives
\begin{equation}
f_Z(z) = \frac{1}{(s+w)\,z^{2}}, \qquad z > \frac{1}{s+w}.\label{eq:1/Duniform}
\end{equation}

\subsection{PDF of $BL/D$}\label{sec:BL/Dunif}
One can write $BL/D$ as the product $XY$, with $X = BL$ and $Y = 1/D$, which are independent with densities given respectively by Eqs. \eqref{eq:BLuniform} and \eqref{eq:1/Duniform}. 
Applying the product formula given by Eq. \eqref{eq:Bl}, one finds the limits of integration  by requiring both $f_X(x) > 0$ and $f_Y(z/x) > 0$, where $y = z/x$. 

The support of $Y = 1/D$ is $y > \frac{1}{s+w}$, so $\frac{z}{x} > \frac{1}{s+w}$. Therefore, the upper bound is given by $x < z(s+w)$. The support of $Y$ is unbounded above, so $y < \infty$ only requires $x > 0$ for fixed $z$, which gives the lower limit. Finally, the support of $X = BL$ is $0 < x < (s+w)^2$, which imposes a second upper bound. Since both upper bounds must hold simultaneously, the  limits of integration are given by
\[
0 < x < \min\!\big((s+w)^2,\; z(s+w)\big).
\]
Since $z(s+w) \le (s+w)^2$ exactly when $z \le s+w$, the upper limit equals $z(s+w)$ for $0 < z \le s+w$ and $(s+w)^2$ for $z > s+w$. Because $x > 0$, one has $|x| = x$, and substituting the densities from Eq.~\eqref{eq:BLuniform} and Eq.~\eqref{eq:1/Duniform} into Eq.~\eqref{eq:Bl} gives
\begin{equation}
f_Z(z) = \int_{0}^{\min\left((s+w)^2,\; z(s+w)\right)} \frac{1}{(s + w)^2} \ln\left( \frac{(s + w)^2}{x} \right) \cdot \frac{1}{(s + w)} \cdot \frac{1}{\left( \frac{z}{x} \right)^2} \cdot \frac{1}{x} \, dx,
\end{equation}
which evaluates to
\begin{equation}\label{eq:bl/d uniform nonuniform app}
f_{Z}(z)=
\begin{cases}
\dfrac{2\ln\left (\dfrac{s+w}{z}\right )+1}{4(s+w)}, & 0<z\le s+w,\\[15pt]
\dfrac{s+w}{4z^{2}}, & z>s+w.
\end{cases}
\end{equation}

\section{Figures Associated with the Probability of $X_2$ Surviving in the Simplified Model and Going Extinct in the Foundational Model}\label{sec:Appendix-prob-inconsist}

To determine the limits of integration of the probability integral, the inequality 
 $\frac{r_1 + r_2}{2} < t <r_1 $ must be considered. Figure \ref{fig:hatched-prob1,fig4}  shows the overlapping region where both \( r_1 > t \) and \( r_2 < 2t - r_1 \) occur.

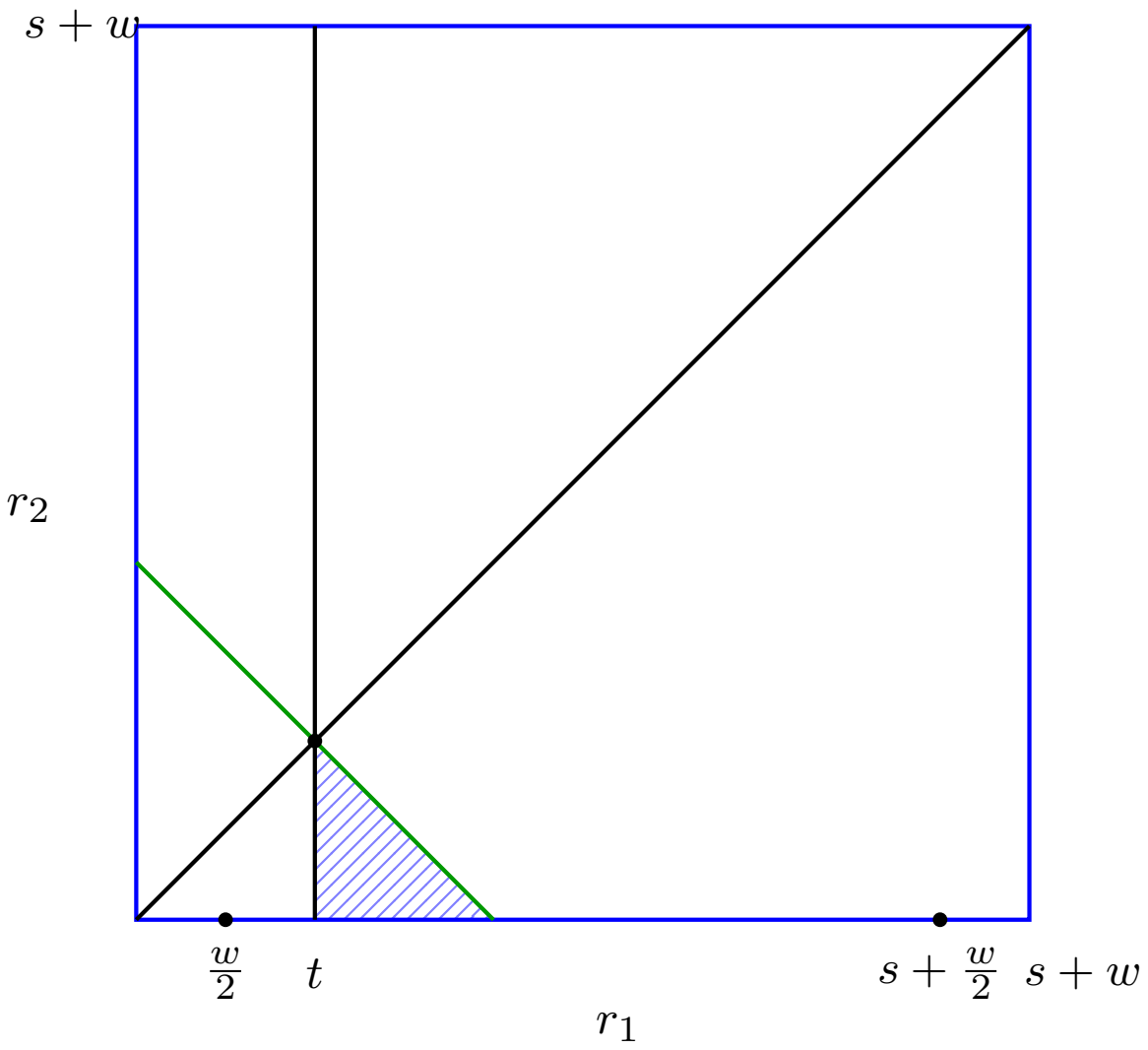
\begin{figure}[b]
\centering
\begin{tikzpicture}[scale=1.2, every node/.style={font=\small}]

  % Hatching the trapezoid
  \fill[pattern=north east lines, pattern color=blue!50]
    (1,0) -- (2,0) -- (1,1) -- cycle;

  % Axes and boundaries
  \draw[thick, blue] (0,0) rectangle (5,5);

  % Vertical lines
  \foreach \x in {1}
      \draw[thick] (\x,0) -- (\x,5);

  % Diagonal line r1 = r2
  \draw[thick] (0,0) -- (5,5);

  % Diagonal line from (1,0) to (0,2)
  \draw[thick, green!60!black] (2,0) -- (0,2);

  % Intersections and dots
  \foreach \p in {(1,1),(0.5,0),(4.5,0)}
      \filldraw[black] \p circle (1pt);

  % Horizontal labels
  \node at (0.5,-0.3) {$\frac{w}{2}$};
  \node at (1,-0.3) {$t$};
  %\node at (4,-0.3) {$t$};
  \node at (4.5,-0.3) {$s+\frac{w}{2}$};
  \node at (5.3,-0.3) {$s+w$};

  % Vertical labels
  
  \node at (-0.3,5) {$s+w$};

  % r1 and r2 axis labels
  \node at (2.7,-0.6) {$r_1$};
  \node at (-0.6,2.3) {$r_2$};

\end{tikzpicture}
\caption{The hatched region represents the area where the conditions $r_1 > t$ and $2t - r_1 > r_2$ overlap (Eq. \ref{eq:X2siR}). This condition leads to \( X_2 \), the predator in a two-species predator-prey system, surviving in the simplified model but going extinct in the foundational model. The equation of the green line is \( r_2 = 2t - r_1 \), while the width of the square is \( s + w \).}
\label{fig:hatched-prob1,fig4}
\end{figure}

Moreover, since both \( r_1 \) and \( r_2 \) are selected randomly from the interval \([c - \frac{w}{2},\, c + \frac{w}{2}]\), the contribution to the probability integral is further restricted to the overlap between the hatched region in Fig.~\ref{fig:hatched-prob1,fig4} and the square region of width \( w \) (centered at \( c \) in both the \( r_1 \) and \( r_2 \) directions. Figure~\ref{fig:hatched-prob1-detail,fig5} shows this smaller region of overlap. As the center of the interval from which $r_1$ and $r_2$ are chosen changes, the small, red square moves along the diagonal of the larger, original square. This motion affects the nature of the overlapping region which contributes to the integral. The two parts of Fig.~\ref{fig:hatched-prob1-detail,fig5} show the overlap region for one choice of $t$ and two choices of $c$.

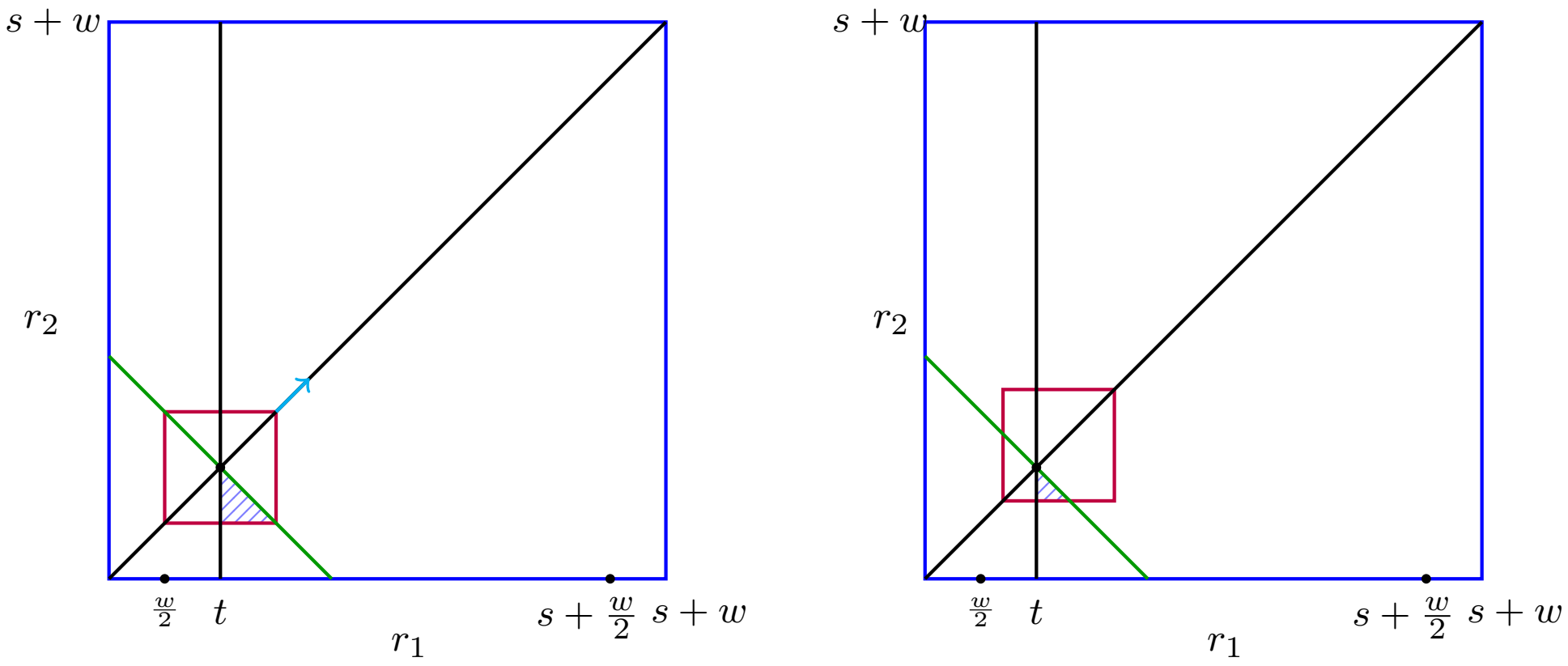
\begin{figure}[t!]
\centering
\begin{subfigure}
\centering
\begin{tikzpicture}[scale=0.91, every node/.style={font=\small}]
  % Hatching the trapezoid
  \fill[pattern=north east lines, pattern color=blue!50]
    (1,1) -- (1,0.5) -- (1.5,0.5) -- cycle;

  % Purple square centered at (1,1) with side length 1
  \draw[thick, purple] (0.5,0.5) rectangle (1.5,1.5);

  % Axes and boundaries
  \draw[thick, blue] (0,0) rectangle (5,5);

  % Vertical lines
  \foreach \x in {1}
      \draw[thick] (\x,0) -- (\x,5);

  % Diagonal line r1 = r2
  \draw[thick] (0,0) -- (5,5);

  % Diagonal line from (1,0) to (0,2)
  \draw[thick, green!60!black] (2,0) -- (0,2);

% shows transition
  \draw[->, thick, cyan] (1.5,1.5) -- (1.8,1.8);

  % Intersections and dots
  \foreach \p in {(1,1),(0.5,0),(4.5,0)}
      \filldraw[black] \p circle (1pt);

  % Horizontal labels
  \node at (0.5,-0.3) {\tiny$\frac{w}{2}$};
  \node at (1,-0.3) {$t$};
  %\node at (4,-0.3) {\scriptsize$t$};
  %\node at (4.5,-0.3) {\tiny$s+\frac{w}{2}$};
  \node[black] at (4.3,-0.35) {\scriptsize$s+\frac{w}{2}$};
  \node at (5.3,-0.3) {\scriptsize$s+w$};

  % Vertical labels
 
  \node at (-0.5,5) {$s+w$};

  % r1 and r2 axis labels
  \node at (2.7,-0.6) {$r_1$};
  \node at (-0.6,2.3) {$r_2$};
\end{tikzpicture}
\end{subfigure}
%\hfill
\hspace{0.008\textwidth}
\begin{subfigure}
\centering
\begin{tikzpicture}[scale=0.91, every node/.style={font=\small}]
  % Hatching the trapezoid
  \fill[pattern=north east lines, pattern color=blue!50]
    (1,1) -- (1,0.7) -- (1.3,0.7) -- cycle;

  % Purple square centered at (1,1) with side length 1
  \draw[thick, purple] (0.7,0.7) rectangle (1.7,1.7);

  % Axes and boundaries
  \draw[thick, blue] (0,0) rectangle (5,5);

  % Vertical lines
  \foreach \x in {1}
      \draw[thick] (\x,0) -- (\x,5);

  % Diagonal line r1 = r2
  \draw[thick] (0,0) -- (5,5);

  % Diagonal line from (1,0) to (0,2)
  \draw[thick, green!60!black] (2,0) -- (0,2);

  % Intersections and dots
  \foreach \p in {(1,1),(0.5,0),(4.5,0)}
      \filldraw[black] \p circle (1pt);

  % Horizontal labels
  \node at (0.5,-0.3) {\tiny$\frac{w}{2}$};
  \node at (1,-0.3) {$t$};
  %\node at (4,-0.3) {$t$};
  %\node at (4.5,-0.3) {\tiny$s+\frac{w}{2}$};
  \node[black] at (4.3,-0.35) {\scriptsize$s+\frac{w}{2}$};
  \node at (5.3,-0.3) {$s+w$};

  % Vertical labels
  
  \node at (-0.4,5) {$s+w$};

  % r1 and r2 axis labels
  \node at (2.7,-0.6) {$r_1$};
  \node at (-0.3,2.3) {$r_2$};
\end{tikzpicture}

\end{subfigure}

\caption{Illustration of the blue hatched region for two values of $c$ when $r_1 > t$ and $2t - r_1 > r_2$, and where both $r_1$ and $r_2$ are selected  uniformly from $[c - \frac{w}{2},\, c + \frac{w}{2}]$. The equation of the green line is \( r_2 = 2t - r_1 \), the width of the red square is \( w \), and the width of the blue square is $s+w$. The left figure shows the blue hatched region for one
choice of c. As c changes, the red square moves along the diagonal as indicated by the
cyan arrow. As it moves, the right figure shows how the blue hatched region changes.}
\label{fig:hatched-prob1-detail,fig5}
\end{figure}

\section{Derivation of the Properties of $P_1(s,w)$ and $P_2(s,w)$}\label{sec:P_properties}

Below are the detailed derivations for the properties of $P_1(s,w)$ and $P_2(s,w)$ presented in Sec. \ref{sec:P1P2props}. 

\paragraph{Scale invariance ($w/s$)}
We introduce the dimensionless variability ratio $\epsilon = w/s$ so that $w = \epsilon s$. Rewriting the logarithmic terms in Eqs.(\ref{eq:P1soln}) and (\ref{eq:P2soln}) using $\ln(2s+w) = \ln s + \ln(2+\epsilon)$, $\ln(s+w) = \ln s + \ln(1+\epsilon)$, and $\ln w = \ln s + \ln\epsilon$, one finds that every polynomial coefficient in the numerators of Eqs. (\ref{eq:P1soln}) and (\ref{eq:P2soln}) is $s^4$ times some polynomial in $\epsilon$. Grouping all $s^4 \ln s$ terms in Eq.~(\ref{eq:P1soln}) gives the polynomial coefficient
\begin{equation}
    3(2+\epsilon)^4 - 12\big[(1+\epsilon)^4 - 2\epsilon^3\big] - 12(3+4\epsilon) + 9\epsilon^4 = 0,
\end{equation}
while grouping all $s^4 \ln s$ terms in Eq.~(\ref{eq:P2soln}) gives
\begin{equation}
    -3(2+\epsilon)^4 + 12(3 + 8\epsilon + 6\epsilon^2 + 2\epsilon^3 - \epsilon^4) + 12 + 15\epsilon^4 = 0.
\end{equation}
Factoring out $s^4$ from the remaining numerator terms cancels with the $s^4$ factor in the denominator. The end results are the functions of $\epsilon$ given as
\begin{align}
    P_1(s,w) = \tilde{P}_1(\epsilon) &= \frac{1}{576\epsilon^2(1+\epsilon)}\Big[2\epsilon(31\epsilon^2 - 6) - 24(1+\epsilon)(2 + 2\epsilon + \epsilon^2)\ln 2 \nonumber \\
    &\quad + 3(2+\epsilon)^4\ln(2+\epsilon) - 12\big[(1+\epsilon)^4 - 2\epsilon^3\big]\ln(1+\epsilon) + 9\epsilon^4\ln\epsilon\Big], \label{eq:P1eps} \\
    P_2(s,w) = \tilde{P}_2(\epsilon) &= \frac{1}{576\epsilon^2(1+\epsilon)}\Big[2\epsilon(13\epsilon^2 - 18\epsilon - 6) + 24(1+\epsilon)(2 + 2\epsilon + \epsilon^2)\ln 2 \nonumber \\
    &\quad - 3(2+\epsilon)^4\ln(2+\epsilon) + 15\epsilon^4\ln\epsilon \nonumber \\
    &\quad + 12(3 + 8\epsilon + 6\epsilon^2 + 2\epsilon^3 - \epsilon^4)\ln(1+\epsilon)\Big]. \label{eq:P2eps}
\end{align}
Thus, $P_1(s,w)$ and $P_2(s,w)$ depend only on the dimensionless ratio $\epsilon = w/s$.

\paragraph{Small-heterogeneity regime ($w \ll s$)}
To find the asymptotic behavior as $\epsilon = w/s \to 0^+$, we substitute the Taylor expansions
\begin{align}
    \ln(2+\epsilon) &= \ln 2 + \frac{\epsilon}{2} - \frac{\epsilon^2}{8} + \frac{\epsilon^3}{24} - \frac{\epsilon^4}{64} + \mathcal{O}(\epsilon^5), \\
    \ln(1+\epsilon) &= \epsilon - \frac{\epsilon^2}{2} + \frac{\epsilon^3}{3} - \frac{\epsilon^4}{4} + \mathcal{O}(\epsilon^5),
\end{align}
into Eqs. (\ref{eq:P1eps}) and (\ref{eq:P2eps}). In expanding the numerators in powers of $\epsilon$, one can show that the $\mathcal{O}(1)$, $\mathcal{O}(\epsilon)$, and $\mathcal{O}(\epsilon^2)$ terms cancel, leaving
\begin{align}
    \tilde{P}_1(\epsilon) &= \frac{36\epsilon^3 + 9\epsilon^4\ln\epsilon + \mathcal{O}(\epsilon^4)}{576\epsilon^2(1+\epsilon)} = \frac{1}{16}\epsilon + \frac{1}{64}\epsilon^2\ln\epsilon + \mathcal{O}(\epsilon^2), \\
    \tilde{P}_2(\epsilon) &= \frac{36\epsilon^3 + 15\epsilon^4\ln\epsilon + \mathcal{O}(\epsilon^4)}{576\epsilon^2(1+\epsilon)} = \frac{1}{16}\epsilon + \frac{5}{192}\epsilon^2\ln\epsilon + \mathcal{O}(\epsilon^2).
\end{align}
Replacing $\epsilon = w/s$ gives the small-heterogeneity expressions found in Sec. \ref{sec:P1P2props}. Summing $\tilde{P}_1(\epsilon)$ and $\tilde{P}_2(\epsilon)$ gives
\begin{equation}
    P(s,w) = P_1(s,w) + P_2(s,w) = \frac{1}{8}\left(\frac{w}{s}\right) + \frac{1}{24}\left(\frac{w}{s}\right)^2\ln\!\left(\frac{w}{s}\right) + \mathcal{O}\!\left(\frac{w^2}{s^2}\right).
\end{equation}
Solving $\tilde{P}_1(\epsilon) + \tilde{P}_2(\epsilon) = 0.01$ numerically gives $\epsilon \approx 0.0935$, which confirms that $P(s,w) < 1\%$ whenever $w/s \le 0.09$.

\paragraph{Maximal admissible variability ($w = s$)}
Setting $\epsilon = 1$ ($w = s$) in Eqs.(\ref{eq:P1eps}) and (\ref{eq:P2eps}) gives
\begin{align}
    P_1(s,s) = \tilde{P}_1(1) &= \frac{50 - 240\ln 2 + 243\ln 3 - 168\ln 2}{1152}  \approx 0.0297, \\
    P_2(s,s) = \tilde{P}_2(1) &= \frac{-22 + 240\ln 2 - 243\ln 3 + 216\ln 2}{1152}  \approx 0.0235.
\end{align}
When summing these two expressions, the $\ln 3$ terms  cancel and one obtains
\begin{equation}
    P(s,s) = P_1(s,s) + P_2(s,s) = \frac{28 + 48\ln 2}{1152}  \approx 0.0532.
\end{equation}

\paragraph{Large-width saturation ($w \to \infty$)}
We relax the restriction $w \le s$ and evaluate Eqs. (\ref{eq:P1eps}) and (\ref{eq:P2eps}) as $\epsilon = w/s \to \infty$. Substituting the large-$\epsilon$ expansions
\begin{align}
    \ln(2+\epsilon) &= \ln\epsilon + \ln\!\left(1 + \frac{2}{\epsilon}\right) = \ln\epsilon + \frac{2}{\epsilon} - \frac{2}{\epsilon^2} + \mathcal{O}(\epsilon^{-3}), \\
    \ln(1+\epsilon) &= \ln\epsilon + \ln\!\left(1 + \frac{1}{\epsilon}\right) = \ln\epsilon + \frac{1}{\epsilon} - \frac{1}{2\epsilon^2} + \mathcal{O}(\epsilon^{-3}),
\end{align}
leads to
\begin{align}
    \tilde{P}_1(\epsilon) &= \frac{(56 - 24\ln 2)\epsilon^3 + \mathcal{O}(\epsilon^2\ln\epsilon)}{576\epsilon^2(1+\epsilon)}, \\
    \tilde{P}_2(\epsilon) &= \frac{(8 + 24\ln 2)\epsilon^3 + \mathcal{O}(\epsilon^2\ln\epsilon)}{576\epsilon^2(1+\epsilon)}.
\end{align}
In the limit as $\epsilon \to \infty$, one finds the finite saturation values
\begin{align}
    \lim_{w\to\infty} P_1(s,w) &= \frac{56 - 24\ln 2}{576}  \approx 0.0683, \\
    \lim_{w\to\infty} P_2(s,w) &= \frac{8 + 24\ln 2}{576}  \approx 0.0428,
\end{align}
which sum to $\lim_{w\to\infty} P(s,w) = 1/9 \approx 0.1111$.

\section{PDF of $Z=BL/D$ for $B$, $L$, and $D$ Sampled Non-Uniformly}\label{sec:PDF_nonunif}
When $B$, $L$, and $D$ are sampled independently from the non-uniform distribution given by Eq. (\ref{piecewise_f:BL_over_D}) with $w<s$, the PDF of $Z=BL$ is given as
\begin{equation}
    f_{BL}(z) = \int_{\frac{z}{(s+w)}}^{(s+w)} f_Y(y) \, f_Y\left( \frac{z}{y} \right) \frac{1}{|y|} \, dy,
    \label{eq:Blnu}
\end{equation}
with $f_Y(y)$ defined by Eq. (\ref{piecewise_f:BL_over_D}).
Because the non-uniform $f_Y$ is piecewise-defined, with transition points at $w$, $s$ and $s+w$, the interval of integration is split wherever $y$ or $z/y$ crosses one of the transition points. The final result for the PDF of the distribution $BL$ is given as
\begin{scriptsize}
\begin{equation}
f_{BL}(z)=\frac{1}{s^{2}w^{2}}
\begin{cases}
z\left[\ln\dfrac{s^{2}w^{2}}{z\,(s+w)^{2}}+2\right], & 0<z\le w^{2},\\[12pt]
w^{2}\left[\ln\dfrac{z}{w^{2}}+2\right]+2z\ln\dfrac{s}{s+w}, & w^{2}<z\le sw,\\[12pt]
\begin{aligned}
&4sw+2w^{2}-4z+(2sw+w^{2}+2z)\ln z\\
&\;-2(sw+w^{2}+z)\ln w-2sw\ln s\\ &\;-2z\ln(s+w),
\end{aligned} & sw<z\le w(s+w),\\[12pt]
w\left[2(s+w)\ln(s+w)-2s\ln s-w\ln z-2w\right], & w(s+w)<z\le s^{2},\\[12pt]
\begin{aligned}
&2(s^{2}-w^{2})-2z+(s^{2}-w^{2}+z)\ln z\\
&\;-2(s^{2}+sw+z)\ln s+2w(s+w)\ln(s+w),
\end{aligned} & s^{2}<z\le s(s+w),\\[12pt]
\left[(s+w)^{2}+z\right]\ln\dfrac{(s+w)^{2}}{z} -2\left[(s+w)^{2}-z\right],
 & s(s+w)<z<(s+w)^{2},
\end{cases}
\label{eq:BLnonuniformA}
\end{equation}
\end{scriptsize}
when $s^{2} \ge w(s+w)$,
and as
\begin{scriptsize}
\begin{equation}
f_{BL}(z)=\frac{1}{s^{2}w^{2}}
\begin{cases}
z\left[\ln\dfrac{s^{2}w^{2}}{z\,(s+w)^{2}}+2\right], & 0<z\le w^{2},\\[12pt]
w^{2}\left[\ln\dfrac{z}{w^{2}}+2\right]+2z\ln\dfrac{s}{s+w}, & w^{2}<z\le sw,\\[12pt]
\begin{aligned}
&4sw+2w^{2}-4z+(2sw+w^{2}+2z)\ln z\\
&\;-2(sw+w^{2}+z)\ln w-2sw\ln s\\
&\;-2z\ln(s+w),
\end{aligned} & sw<z\le s^{2},\\[12pt]
\begin{aligned}
&2(s+w)^{2}-6z+\left[(s+w)^{2}+3z\right]\ln z\\
&\;-2(s^{2}+sw+z)\ln s-2(sw+w^{2}+z)\ln w\\
&\;-2z\ln(s+w),
\end{aligned} & s^{2}<z\le w(s+w),\\[12pt]
\begin{aligned}
&2(s^{2}-w^{2})-2z+(s^{2}-w^{2}+z)\ln z\\
&\;-2(s^{2}+sw+z)\ln s+2w(s+w)\ln(s+w),
\end{aligned} & w(s+w)<z\le s(s+w),\\[12pt]
\left[(s+w)^{2}+z\right]\ln\dfrac{(s+w)^{2}}{z}-2\left[(s+w)^{2}-z\right], & s(s+w)<z<(s+w)^{2},
\end{cases}
\label{eq:BLnonuniformB}
\end{equation}
\end{scriptsize}
when $s^{2} < w(s+w)$.

\end{appendices}

\clearpage

\section*{Statements and Declarations}

\subsection*{Funding}
This work was funded by the National Science Foundation Award No. DMS-1853610.

\subsection*{Competing Interests}

The authors have no relevant financial or non-financial interests to disclose.

%\subsection*{Ethics approval}
%Not applicable.

%\subsection*{Consent to participate}
%Not applicable.

%\subsection*{Consent for publication}
%Not applicable.

\subsection*{Availability of data and material}
The data is available on request.

\subsection*{Code availability}
The code is available on request.

\subsection*{Authors' Contributions}
Sepideh Vafaie, Deepak Bal, Michael Thorne, and Eric Forgoston conceived and developed the study.  All authors were involved in the theoretical and computational analysis. Eric Forgoston secured funding and managed the project. Sepideh Vafaie wrote the initial draft of the manuscript. All authors wrote, commented on, and edited the manuscript. All authors read and approved the final draft of the manuscript.

\clearpage


\bibliography{Refs}

@incollection{winemiller1996food,
  title={Food webs: what can they tell us about the world?},
  author={Winemiller, Kirk O and Polis, Gary A},
  booktitle={Food Webs: Integration of Patterns \& Dynamics},
  pages={1--22},
  year={1996},
  publisher={Springer}
}

@book{pimm1982food,
  title={Food {W}ebs},
  author={Pimm, Stuart},
  year={1982},
  publisher={Chapman \& Hall, London.}
}

@incollection{hall1993food,
  title={Food webs: theory and reality},
  author={Hall, Stephen J and Raffaelli, Dave G},
  booktitle={Advances in Ecological Research},
  volume={24},
  pages={187--239},
  year={1993},
  publisher={Elsevier}
}

@book{elton1927,
  title={Animal Ecology},
  author={Elton, Charles},
  year={1927},
  publisher={Sidgwick \& Jackson, London.}
}

@Manual{R,
     title = {R: A Language and Environment for Statistical Computing},
     author = {{R Core Team}},
     organization = {R Foundation for Statistical Computing},
     address = {Vienna, Austria},
     year = {2021},
     url = {https://www.R-project.org/},
   }

@article{paine1980,
  title={Food webs: linkage, interaction strength and community infrastructure},
  author={Paine, Robert T},
  journal={Journal of Animal Ecology},
  volume={49},
  number={3},
  pages={667--685},
  year={1980},
  publisher={JSTOR}
}

@article{gard1979persistence,
  title={Persistence in food webs—{I} {L}otka-{V}olterra food chains},
  author={Gard, Thomas C and Hallam, Thomas G},
  journal={Bulletin of Mathematical Biology},
  volume={41},
  number={6},
  pages={877--891},
  year={1979},
  publisher={Elsevier}
}

@article{freedman1977mathematical,
  title={Mathematical analysis of some three-species food-chain models},
  author={Freedman, Herbert I and Waltman, Paul},
  journal={Mathematical Biosciences},
  volume={33},
  number={3-4},
  pages={257--276},
  year={1977},
  publisher={Elsevier}
}

@book{may2001stability,
  title={Stability and complexity in model ecosystems},
  author={May, Robert M},
  volume={6},
  year={2001},
  publisher={Princeton University Press}
}

@article{rescigno1972struggle,
  title={The struggle for life: {III}. {A} predator-prey chain},
  author={Rescigno, Aldo and Jones, Karen Gay},
  journal={The Bulletin of Mathematical Biophysics},
  volume={34},
  number={4},
  pages={521--532},
  year={1972},
  publisher={Springer}
}

@article{yorke1973predator,
  title={Predator-prey patterns},
  author={Yorke, James A and Anderson Jr, William N},
  journal={Proceedings of the National Academy of Sciences},
  volume={70},
  number={7},
  pages={2069--2071},
  year={1973}
}

@article{hening2018stochastic,
  title={Stochastic {L}otka--{V}olterra food chains},
  author={Hening, Alexandru and Nguyen, Dang H},
  journal={Journal of Mathematical Biology},
  volume={77},
  number={1},
  pages={135--163},
  year={2018},
  publisher={Springer}
}

@article{vafaie2025exploring,
  title={Exploring the dynamics of {L}otka--{V}olterra systems: Efficiency, extinction order, and predictive machine learning},
  author={Vafaie, Sepideh and Bal, Deepak and Thorne, Michael AS and Forgoston, Eric},
  journal={Chaos: An Interdisciplinary Journal of Nonlinear Science},
  volume={35},
  number={3},
  year={2025},
  publisher={AIP Publishing}
}

@article{harrison1979,
  title={Global stability of food chains},
  author={Harrison, Gary W},
  journal={The American Naturalist},
  volume={114},
  number={3},
  pages={455--457},
  year={1979},
  publisher={University of Chicago Press}
}

@software{Mathematica,
  author   = {{Wolfram Research, Inc.}},
  title    = {Mathematica},
  version  = {15.0},
  location = {Champaign, IL},
  url      = {https://wolfram.com},
  year     = {2026}
}

@article{lotka1920undamped,
  title={Undamped oscillations derived from the law of mass action.},
  author={Lotka, Alfred J},
  journal={Journal of the American Chemical Society},
  volume={42},
  number={8},
  pages={1595--1599},
  year={1920},
  publisher={ACS Publications}
}

@article{lotka1927fluctuations,
  title={Fluctuations in the abundance of a species considered mathematically},
  author={Lotka, Alfred J},
  journal={Nature},
  volume={119},
  number={2983},
  pages={12--12},
  year={1927},
  publisher={Nature Publishing Group UK, London}
}

@article{massarelli2014effect,
  title={Effect of parity on productivity and sustainability of {L}otka--{V}olterra food chains: bounded orbits in food chains},
  author={Massarelli, Nicole and Hoffman, Kathleen and Previte, Joseph P},
  journal={Journal of Mathematical Biology},
  volume={69},
  number={6},
  pages={1609--1626},
  year={2014},
  publisher={Springer}
}

@article{benaim2020stochastic,
  title={Stochastic persistence in degenerate stochastic {L}otka-{V}olterra food chains},
  author={Bena{\"\i}m, Michel and Bourquin, Antoine and Nguyen, Dang H},
  journal={arXiv preprint arXiv:2012.01215},
  year={2020}
}

@article{bourquin2023persistence,
  title={Persistence in randomly switched {L}otka-{V}olterra food chains},
  author={Bourquin, Antoine},
  journal={ESAIM: Probability and Statistics},
  volume={27},
  pages={324--344},
  year={2023},
  publisher={EDP Sciences}
}

@article{hening2018b,
  title={Persistence in Stochastic {L}otka--{V}olterra Food Chains with Intraspecific Competition},
  author={Hening, Alexandru and Nguyen, Dang H},
  journal={Bulletin of Mathematical Biology},
  volume={80},
  number={10},
  pages={2527--2560},
  year={2018},
  publisher={Springer}
}

@article{pimm1980,
  title={Food web design and the effect of species deletion},
  author={Pimm, Stuart L},
  journal={Oikos},
  pages={139--149},
  year={1980},
  publisher={JSTOR}
}

@article{holt1997,
  title={A theoretical framework for intraguild predation},
  author={Holt, Robert D and Polis, Gary A},
  journal={The American Naturalist},
  volume={149},
  number={4},
  pages={745--764},
  year={1997},
  publisher={University of Chicago Press}
}

@article{grilli2017,
  title={Feasibility and coexistence of large ecological communities},
  author={Grilli, Jacopo and Adorisio, Matteo and Suweis, Samir and Barab{\'a}s, Gy{\"o}rgy and Banavar, Jayanth R and Allesina, Stefano and Maritan, Amos},
  journal={Nature Communications},
  volume={8},
  number={1},
  pages={14389},
  year={2017},
  publisher={Nature Publishing Group UK, London}
}

 % Choose your preferred style
\end{document}